\documentclass[aps,prd,onecolumn,superscriptaddress,nofootinbib,amsmath,amssymb]{revtex4-2}

\usepackage{mathtools}
\usepackage{bm}
\usepackage{mathrsfs}   
\usepackage{graphicx}
\usepackage[colorlinks=true,linkcolor=blue,citecolor=blue,urlcolor=blue]{hyperref}

\begin{document}

\title{Covariant quantum mechanics in curved spacetimes: From black hole horizons to minisuperspace cosmology}

\author{L. Horoto}
\email{22408916@sun.ac.za}
\affiliation{Department of Physics, Stellenbosch University, Stellenbosch, South Africa}

\author{F. G. Scholtz}
\affiliation{Department of Physics, Stellenbosch University, Stellenbosch, South Africa}

\date{\today}

\begin{abstract}
We write the dynamics of a relativistic particle in terms of velocity components along a set of translation one-forms \(\xi^{a}{}_{\mu}\), so that each term of the Euler--Lagrange equations is separately covariant, and derive the associated Poisson structure; classically this is Hamel's formulation in quasi-velocities. The translation fields define a quantization prescription: the momenta are represented by the vector fields \(-i\xi_{a}\), and requiring these operators to be symmetric fixes the inner-product measure. In time-independent gravitational backgrounds this yields Schr\"odinger equations, with a gravitomagnetic potential in the stationary case, that differ from the minimally coupled Klein--Gordon equation by a single potential of order \(\hbar^{2}\) determined by the translation fields. The prescription does not remove the ordering ambiguity of curved-space quantum mechanics, but ties it to the choice of translation fields, which we fix by four requirements that apply to test particles and minisuperspaces alike. As consistency checks, near-horizon dynamics in Schwarzschild and slowly rotating Kerr backgrounds reproduces thermal tunnelling at the Hawking temperature \(T_{H}=1/(8\pi\mathscr{G}\mathrm{M})\), including the superradiant shift, and FLRW minisuperspace yields a Wheeler--DeWitt equation with a definite ordering and an internal-time Schr\"odinger evolution that is unitary without a boundary condition at zero scale factor. In anisotropic Bianchi~I and \(SU(2)\)-field minisuperspaces the requirements fix the translation fields completely; in the latter the momenta close on \(\mathfrak{su}(2)\) with structure constants set by the geometry, and the stiff-matter term of the Friedmann equation is quantized.
\end{abstract}

\maketitle

\section{Introduction}\label{sec:intro}
Quantum mechanics on curved backgrounds is usually formulated by importing flat-space canonical structures and then enforcing covariance via minimal substitution \cite{DeWitt1957,BirrellDavies1982,ParkerToms2009}. The resulting Schr\"odinger operator is ambiguous: different quantization schemes (operator ordering, path-integral time slicing, or confinement of a particle to a curved submanifold) lead to curvature-dependent terms whose coefficients differ from one prescription to another \cite{DeWitt1957,kleinert2006path,JensenKoppe1971,daCosta1981}. At the same time, gravity has measurable effects on quantum systems, from the phase shift in neutron interferometry \cite{COW1975} to the gravitational redshift of atomic transitions over height differences of less than a metre \cite{Chou2010}, and curvature-induced shifts of atomic levels have been predicted \cite{Parker1980}. The question of the correct curved-space Schr\"odinger equation is therefore not merely formal. The classical Euler--Lagrange equations are covariant under point transformations, although not manifestly so, and covariance of the space of solutions is all that the classical theory requires. Quantization, however, requires a decision about which momenta are represented as operators, and on which Hilbert space, and it is at this stage that the choice of coordinates enters \cite{DeWitt1957,Podolsky1928}.

In this work we propose a construction in which these choices are tied to geometric data. The key step is to distinguish the manifold on which the Lagrangian is naturally defined from the physical spacetime, introducing generalized variables \(\mathrm{X}^{a}(x)\) and covariant velocities built from translation one-forms \(\xi^{a}{}_{\mu}\). This yields Euler--Lagrange equations in which each term is separately covariant---classically, Hamel's equations in quasi-velocities \cite{Hamel1904,BlochMarsdenZenkov2009}---and an induced Poisson structure that together provide a Hamiltonian evolution generator, within the standard geometric formulation of mechanics \cite{Arnold1989,AbrahamMarsden1978,MarsdenRatiu1999,Souriau1997}. The decomposition of \(\xi^{a}{}_{\mu}\) into an exact part and a translational potential is structurally similar to the tetrad of translational gauge theories and teleparallel gravity \cite{HayashiNakano1967,Cho1976,Hehl1976,Hayashi1977,HayashiShirafuji1979,AldrovandiPereira2013}, although, as we shall see, here the \(\xi^{a}{}_{\mu}\) are not arbitrary tetrads. The momenta along the translation fields are represented by the vector fields \(-i\xi_{a}\), which are symmetric with respect to a measure determined by the fields, and the resulting curved-space Schr\"odinger equation differs from minimal coupling by a definite potential of order \(\hbar^{2}\) \cite{DeWitt1957,Podolsky1928}. This does not remove the factor-ordering ambiguity of quantum mechanics on curved spaces: other terms of that order can always be added by hand, and only observation can decide between them. What the construction does is tie the ordering to the choice of translation fields, for which we state explicit selection rules, so that the terms of order \(\hbar^{2}\) become definite, if small, predictions.

We then apply the formalism to several settings of physical interest. These include quantum mechanics on group manifolds, static and stationary gravitational fields (where a gravitomagnetic potential appears), near-horizon dynamics in Schwarzschild and Kerr backgrounds (highlighting tunneling and branch-cut structure \cite{Hawking1975,ParikhWilczek2000}), and minisuperspace cosmology, where both timeless (Wheeler--DeWitt) \cite{Wheeler1967,Misner1969,Kiefer2012} and internal-time quantum evolutions arise within a single coherent variational framework, providing a simple setting in which to discuss the problem of time \cite{Kuchar2011,Isham1993,Rovelli2004}. The black-hole and FLRW applications reproduce known results and serve as consistency checks. The anisotropic minisuperspaces of Sec.~\ref{sec:anisotropic} show what the selection rules add: they fix the quantization completely, and when the configuration space admits no flat gauge the momenta close on a non-Abelian algebra whose structure constants are set by the geometry.

\paragraph{Relation to previous work.}
The covariant equations of motion derived in Sec.~\ref{sec:dynamics} are the Euler--Lagrange equations written in quasi-velocities, that is, Hamel's equations \cite{Hamel1904,BlochMarsdenZenkov2009}, which reduce to the Euler--Poincar\'e equations when the frame is left invariant on a Lie group \cite{BlochMarsdenZenkov2009,MarsdenRatiu1999}. Equivalently, they are the equations of motion written with the Weitzenb\"ock connection of the frame \(\xi^{a}{}_{\mu}\), whose torsion acts as a force, as in teleparallel gravity \cite{deAndradePereira1997,AldrovandiPereira2013}. The closest construction in the quantum literature is Kleinert's nonholonomic mapping principle \cite{kleinert2006path,Kleinert1997,Kleinert2000}, which maps flat-space dynamics into curved space through a non-integrable frame, \(dx^{a}=e^{a}{}_{\mu}dq^{\mu}\), the same step as \(\mathrm{DX}^{a}=\xi^{a}{}_{\mu}dx^{\mu}\) here. In the path integral the Jacobian of this mapping cancels DeWitt's curvature term and leaves the Laplace--Beltrami operator \cite{Kleinert1997}, as in Sec.~\ref{sec:group}. Classically, however, Kleinert varies the action nonholonomically and obtains autoparallels with a torsion force \cite{Kleinert2000}, whereas Eq.~\eqref{eq::ModifiedEL} below is an exact rewriting of the Euler--Lagrange equations and keeps the geodesics.

Representing momenta by vector fields on configuration space goes back to Podolsky and DeWitt \cite{Podolsky1928,DeWitt1952,DeWitt1957}. When those fields are Killing, the resulting operators are Hermitian only with respect to an invariant measure, and the momenta can be quantized before the Hamiltonian \cite{Carinena2017}. Momentum operators given by Killing fields with geodesic integral curves exist only on flat spaces and on spaces of constant positive curvature in dimensions one, three and seven \cite{Schurmann2022}. The present construction extends this to translation fields that are not Killing, with the inner product fixed by the weighted Hermiticity condition~\eqref{eq:hermiticity}. That condition gives \(\operatorname{div}\xi_{a}=-2\,\xi_{a}(\ln\varphi)\), so the unitary map \(\Psi\to\varphi\Psi\) used in Sec.~\ref{sec:stationary} carries \(-i\xi_{a}\) on \(L^{2}(\sqrt{g}\,\varphi^{2}d^{3}x)\) to \(-i\bigl(\xi_{a}+\tfrac12\operatorname{div}\xi_{a}\bigr)\) on \(L^{2}(\sqrt{g}\,d^{3}x)\), the symmetrized momentum of DeWitt \cite{DeWitt1952} also used in Ref.~\cite{Schurmann2022}. What is specific to the construction is therefore the choice of the fields, not the form of the operators. Requiring the generating fields to be complete, so that the operators are self-adjoint, is also part of Isham's canonical-group quantization, in which the momenta generate a group acting transitively on configuration space and dilations replace translations on the half-line \cite{Isham1984}; the same replacement occurs in Sec.~\ref{sec:minisuperspace}.

In quantum cosmology, minisuperspace symmetries have been used to complete the Dirac quantization of Bianchi models \cite{AshtekarTateUggla1993} and, as conditional symmetries \cite{Kuchar1982} generated by conformal Killing fields of the supermetric and the potential, to restrict the wave function \cite{Christodoulakis2002,Christodoulakis2014}. The ordering itself has been fixed by requiring covariance in minisuperspace, under redefinitions of the coordinates \cite{HawkingPage1986} and also of the lapse \cite{Halliwell1988}; Sec.~\ref{sec:cosmology} compares these orderings with the ones selected here. Promoting the spatial curvature to a constant of motion conjugate to an internal time parallels unimodular gravity \cite{Unruh1989,HenneauxTeitelboim1989} and the proposal that the conjugates of the constants of nature serve as cosmological clocks \cite{Magueijo2021,Magueijo2022}. Finally, non-commutative quantum cosmology usually postulates constant deformation parameters for the minisuperspace variables or their momenta \cite{GarciaCompean2002,Bastos2008}. Here, by contrast, the non-commutativity of the momenta is fixed by the geometry of the translation fields and carries no free parameter.

\section{Lagrangian and Hamiltonian dynamics revisited}\label{sec:dynamics}
\paragraph{Conventions.} Throughout we use units \(\hbar=c=1\) and set the mass of the test particle to unity, \(m=1\), displaying \(\hbar\) only where it marks a term of quantum origin; Newton's constant is kept explicit and denoted \(\mathscr{G}\). The spacetime signature is \((-,+,+,+)\). Greek indices \(\mu,\nu,\ldots=0,\dots,3\) are spacetime coordinate indices, Latin indices \(a,b,\ldots=0,\dots,3\) label the translational fields \(\xi^{a}{}_{\mu}\) and are raised and lowered with \(\eta_{ab}\), and \(i,j,\ldots=1,2,3\) denote spatial components. Indices \(\mathrm{I},\mathrm{J}=0,\dots,4\) label the extended variables \(\mathrm{X}^{\mathrm{I}}\), and \(\mathrm{A},\mathrm{B}=0,\dots,7\) label phase-space coordinates. In Sec.~\ref{sec:applications} the symbol \(a\) is also used for the Kerr rotation parameter and for the cosmological scale factor, and in Sec.~\ref{sec:kerr} the symbol \(\varphi\), which otherwise denotes the weight of the inner product introduced in Sec.~\ref{sec:static}, is the azimuthal angle; the meaning will be clear from context. We call an operator Hermitian when it is symmetric on a dense domain; self-adjointness is a further requirement, discussed where it matters (Sec.~\ref{sec:applications}).

\subsection{Lagrangian formalism}\label{sec:lagrangian}
Although the Lagrangian \(\mathscr{L}\) is a scalar under general coordinate transformations, and the Euler--Lagrange equations
\begin{equation}\label{Eq::EL}
    \frac{d}{d\tau}\left(\frac{\partial\mathscr{L}}{\partial\frac{dx^{\mu}}{d\tau}} \right)-\frac{\partial\mathscr{L}}{\partial x^{\mu}}=0
\end{equation}
are well known to be covariant under point transformations of configuration space \cite{Arnold1989,MarsdenRatiu1999}, this covariance is not manifest. Neither term on the left-hand side is separately a tensor: the partial derivative \(\partial\mathscr{L}/\partial x^{\mu}\), taken at fixed velocity components, does not transform as a covector, and neither does \(\frac{d}{d\tau}\bigl(\partial\mathscr{L}/\partial\dot{x}^{\mu}\bigr)\). The non-tensorial pieces cancel only in the combination \eqref{Eq::EL}. Our aim is to identify the origin of these non-tensorial pieces and to reformulate the dynamics so that each term is separately covariant. Covariance of the equations, and hence of the space of solutions, does not depend on this reformulation; its purpose is to single out a set of momenta for quantization (Sec.~\ref{sec:hamiltonian}).

One way to see where the non-tensorial pieces come from is to note that they arise when the components of the velocity are treated as independent of the coordinates:
\begin{equation}\label{Eq::CardeshGauge}
    \partial_{\nu}\left(\frac{dx^{\mu}}{d\tau} \right) = 0,
\end{equation}
which encodes the requirement that the components of the tangent vector \(dx^{\mu}/d\tau\) are treated as independent of the spacetime coordinates \(x^{\mu}\). Here, and below, \(dx^{\mu}/d\tau\) is understood as the tangent field of a congruence of curves containing the worldline, so that its spatial derivatives are well defined. While the condition \eqref{Eq::CardeshGauge} is indeed valid in Cartesian coordinates, it does not hold in a general curvilinear coordinate system. In flat spacetime expressed in arbitrary coordinates, the appropriate condition is
\begin{equation}\label{Eq::FlatSpacetimeGauge}
    \nabla_{\mu}\frac{dx^{\nu}}{d\tau}=0,
\end{equation}
where \(\nabla_{\mu}\) denotes the Levi-Civita covariant derivative associated with the (flat) metric in those coordinates.

Consequently, imposing \eqref{Eq::CardeshGauge} while allowing for \(\nabla_{\mu}\frac{dx^{\mu}}{d\tau}\neq 0\) is effectively equivalent to augmenting the left-hand side of \eqref{Eq::EL} by the additional term
\begin{equation}
    -\frac{\partial\mathscr{L}}{\partial\frac{dx^{\lambda}}{d\tau}}\Gamma^{\lambda}{}_{\mu\nu}\frac{dx^{\nu}}{d\tau},
\end{equation}
where \(\Gamma^{\lambda}{}_{\mu\nu}\) are the Christoffel symbols associated with the chosen coordinate system. The presence of this term restores the correct transformation properties, ensuring that the resulting equations of motion are generally covariant, even though the original form \eqref{Eq::EL} is not itself written in a manifestly tensorial manner.
The coordinates \(x^{\mu}\) and their conjugate momenta remain valid local canonical coordinates. What this observation suggests is a different split of the equations, in which the velocities are referred to fields adapted to the geometry rather than to the coordinates. To implement it, we postulate that the manifold on which the Lagrangian is defined is distinct from the physical spacetime manifold, so that the coordinates \(\mathrm{X}^{a}\) introduced on the former do not, in general, coincide with the spacetime coordinates \(x^{\mu}\). Since both coordinate systems ultimately describe the same physical content, we must nevertheless have a functional dependence of the form \(\mathrm{X}^{a} = \mathrm{X}^{a}(x)\).

In the special case of Minkowski spacetime, Cartesian coordinates \(\psi^{\mu}\) and their conjugate momenta furnish a globally valid system of phase space coordinates, and the Euler--Lagrange equations preserve their tensorial form when expressed in these Cartesian coordinates. Consequently, one may impose
\[
    \mathrm{X}^{a}(\psi) = \psi^{a}, \qquad \frac{\mathrm{D}\mathrm{X}^{a}}{d\tau} = \frac{d\psi^{a}}{d\tau}
\]
up to an overall Poincar\'e transformation. For a general choice of spacetime coordinates \(x^{\mu}\), we instead write
\[
    \mathrm{X}^{a} = \mathrm{X}^{a}(x), \qquad \frac{\mathrm{D}\mathrm{X}^{a}}{d\tau} = \xi^{a}{}_{\mu}\,\frac{dx^{\mu}}{d\tau}.
\]
If the spacetime admits a global description in terms of Cartesian coordinates, it then follows that
\[
    \xi^{a}{}_{\mu} = \partial_{\mu}\psi^{a}.
\]
The metric of such a spacetime can be expressed as
\[
    g_{\mu\nu} = \xi^{a}{}_{\mu} \, \xi_{a\nu},
\]
and the associated Christoffel symbols reduce to
\begin{equation}
    \Gamma^{\lambda}{}_{\mu\nu} = \xi_{a}{}^{\lambda} \, \partial_{(\mu}\xi^{a}{}_{\nu)}.
\end{equation}
Hence,
\begin{equation}
    \nabla_{(\mu}\xi^{a}{}_{\nu)} = 0.
\end{equation}
Thus, the fields \(\xi^{a}{}_{\mu}\) are not arbitrary tetrads but rather one-forms dual to the Killing vector fields \(\xi_{a}{}^{\lambda}\). The infinitesimal transformations generated by these vector fields correspond to spacetime translations.

In curved spacetime, the \(\xi^{a}{}_{\mu}\) are no longer exact one-forms. Given a set of coordinates \(\phi^{a}\) that reduce to Cartesian coordinates in the flat-spacetime limit, we may decompose \(\xi^{a}{}_{\mu}\) in arbitrary coordinates as
\begin{equation}
    \xi^{a}{}_{\mu} = \partial_{\mu}\phi^{a} + \alpha\,\mathrm{A}^{a}{}_{\mu},
\end{equation}
where \(\alpha\) is a coupling constant that vanishes in the flat-spacetime limit. This decomposition has the same structure as the tetrad of translational gauge theories of gravity and of teleparallel gravity, in which \(\mathrm{A}^{a}{}_{\mu}\) plays the role of a translational gauge potential \cite{Hehl1976,HayashiShirafuji1979,AldrovandiPereira2013}. In the present construction, however, \(\xi^{a}{}_{\mu}\) is not an arbitrary tetrad: as discussed in Sec.~\ref{sec:applications}, it is restricted, up to global Lorentz transformations and diffeomorphisms, by the requirement that the associated momentum operators be Hermitian.
Introducing the definitions
\begin{equation}
    \mathrm{X}^{\mathrm{I}} = \phi^{a}\,\delta_{a}{}^{\mathrm{I}} + \alpha\,\delta_{4}{}^{\mathrm{I}}, \qquad \mathrm{D}_{\mu} = \partial_{\mu} + \mathrm{A}_{\mu},
\end{equation}
where \(\mathrm{I}, \mathrm{J} = 0,1,\dots,4\) and \(\mathrm{A}_{\mu} = \tau_{b}\,\mathrm{A}^{b}{}_{\mu}\) with generators \((\tau_{b})^{\mathrm{I}}{}_{\mathrm{J}} = \delta_{b}{}^{\mathrm{I}}\,\delta^{4}{}_{\mathrm{J}}\), we obtain
\[
    \xi^{a}{}_{\mu} = \mathrm{D}_{\mu}\mathrm{X}^{a}.
\]
This provides a covariant characterization of \(\xi^{a}{}_{\mu}\) in terms of the generalized coordinates \(\mathrm{X}^{\mathrm{I}}\) and the gauge-covariant derivative \(\mathrm{D}_{\mu}\). We postulate that \(\bigl(\mathrm{X}^{a},\frac{\mathrm{DX}^{a}}{d\tau}\bigr)\) furnish a coordinate system on the manifold on which the Lagrangian is defined. Accordingly, the action functional is given by
\begin{equation}
    \mathrm{S}[x(\tau)]=\int d\tau\,\mathscr{L}\!\left(\mathrm{X}^{a}(x),\frac{\mathrm{DX}^{a}}{d\tau}\right).
\end{equation}
The equations of motion are obtained from the variation
\begin{equation}
    \begin{aligned}
    \frac{\delta\mathrm{S}[x(\tau)]}{\delta x^{\mu}(\tau')} 
    =& \int d\tau \left\{\frac{\partial\mathscr{L}}{\partial\bigl(\frac{\mathrm{DX}^{a}}{d\tau}\bigr)}\frac{\delta}{\delta x^{\mu}(\tau')}\frac{\mathrm{DX}^{a}}{d\tau} +\frac{\partial\mathscr{L}}{\partial\mathrm{X}^{a}}\frac{\delta\mathrm{X}^{a}}{\delta x^{\mu}(\tau')} \right\}\\
    =&\int d\tau\Bigg\{\frac{\partial\mathscr{L}}{\partial\bigl(\frac{\mathrm{DX}^{a}}{d\tau}\bigr)}\left( \xi^{a}{}_{\nu}\frac{d}{d\tau}\left(\frac{\delta x^{\nu}(\tau)}{\delta x^{\mu}(\tau')} \right) +{\partial_{\alpha}\xi^{a}{}_{\nu}}\frac{dx^{\nu}}{d\tau}\frac{\delta x^{\alpha}(\tau)}{\delta x^{\mu}(\tau')} \right) +\frac{\partial\mathscr{L}}{\partial\mathrm{X}^{a}}\partial_{\nu}\mathrm{X}^{a}\frac{\delta x^{\nu}(\tau)}{\delta x^{\mu}(\tau')} \Bigg\}\\
    =&-\int d\tau\Bigg\{\xi^{a}{}_{\mu} \frac{d}{d\tau}\left(\frac{\partial\mathscr{L}}{\partial\bigl(\frac{\mathrm{DX}^{a}}{d\tau}\bigr)} \right) +2\frac{\partial\mathscr{L}}{\partial\bigl(\frac{\mathrm{DX}^{a}}{d\tau}\bigr)} \partial_{[\alpha}\xi^{a}{}_{\mu]}\frac{dx^{\alpha}}{d\tau} -\frac{\partial\mathscr{L}}{\partial\mathrm{X}^{a}}\partial_{\mu}\mathrm{X}^{a}\Bigg\}\delta(\tau-\tau')
    \end{aligned}
\end{equation}
and must vanish. Consequently, the generally covariant Euler--Lagrange equations take the form
\begin{equation}\label{eq::ModifiedEL}
    \xi^{a}{}_{\mu} \frac{d}{d\tau}\left(\frac{\partial\mathscr{L}}{\partial\bigl(\frac{\mathrm{DX}^{a}}{d\tau}\bigr)} \right) +2\frac{\partial\mathscr{L}}{\partial\bigl(\frac{\mathrm{DX}^{a}}{d\tau}\bigr)} \partial_{[\alpha}\xi^{a}{}_{\mu]}\frac{dx^{\alpha}}{d\tau} -\frac{\partial\mathscr{L}}{\partial\mathrm{X}^{a}}\partial_{\mu}\mathrm{X}^{a} =0.
\end{equation}
In the special case \(\partial_{[\mu}\xi^{a}{}_{\nu]}=0\), these equations reduce to the standard Euler--Lagrange equations expressed in Cartesian coordinates. Contracted with \(\xi_{b}{}^{\mu}\), Eq.~\eqref{eq::ModifiedEL} is Hamel's equation for the quasi-velocities \(\mathrm{DX}^{a}/d\tau\) \cite{Hamel1904,BlochMarsdenZenkov2009}, which reduces to the Euler--Poincar\'e equation when the frame is left invariant on a Lie group \cite{BlochMarsdenZenkov2009,MarsdenRatiu1999}, the case of Sec.~\ref{sec:group}; equivalently, it is the Euler--Lagrange equation written with the Weitzenb\"ock connection \(\xi_{a}{}^{\lambda}\partial_{\mu}\xi^{a}{}_{\nu}\) of the frame, whose torsion is the antisymmetric term \cite{AldrovandiPereira2013}. The classical content of \eqref{eq::ModifiedEL} is therefore standard; what is specific to the present construction is the role assigned to the frame in the quantum theory.

As a simple check, consider a free particle in the Euclidean plane described in polar coordinates \((r,\theta)\). Then \(\xi^{a}{}_{\mu}=\partial_{\mu}\psi^{a}\) with \(\psi^{1}=r\cos\theta\), \(\psi^{2}=r\sin\theta\), the antisymmetric term in \eqref{eq::ModifiedEL} vanishes identically, and the dual vector fields are \(\xi_{(1)}=\cos\theta\,\partial_{r}-r^{-1}\sin\theta\,\partial_{\theta}\), \(\xi_{(2)}=\sin\theta\,\partial_{r}+r^{-1}\cos\theta\,\partial_{\theta}\). The momentum operators \(-i\xi_{(a)}\) introduced below commute, are Hermitian with respect to the measure \(r\,dr\,d\theta\), and \(\frac{1}{2}\sum_{a}\bigl(-i\xi_{(a)}\bigr)^{2}\) reproduces the flat Laplacian in polar coordinates, with no further ordering choice once the fields \(\xi_{(a)}\) are given. The formalism therefore reproduces standard results whenever \(\xi^{a}{}_{\mu}\) is exact; new features arise only when \(\partial_{[\mu}\xi^{a}{}_{\nu]}\neq0\).
\subsection{Hamiltonian formalism}\label{sec:hamiltonian}
By contracting \eqref{eq::ModifiedEL} with \(dx^{\mu}/d\tau\) and using the identity
\[
\frac{d}{d\tau} = \frac{d}{d\tau}\left(\frac{\mathrm{DX}^{a}}{d\tau} \right)\frac{\partial}{\partial\bigl(\frac{\mathrm{DX}^{a}}{d\tau}\bigr)}+\frac{d\mathrm{X}^{a}}{d\tau}\frac{\partial}{\partial\mathrm{X}^{a}},
\]
we infer that these equations imply the existence of the conserved quantity
\begin{equation}
    \mathrm{H} = \pi_{a}\frac{\mathrm{DX}^{a}}{d\tau}-\mathscr{L},
\end{equation}
where \(\pi_{a}\) denotes the canonical momentum conjugate to \(\mathrm{X}^{a}\).

To elucidate the physical and geometrical meaning of \(\mathrm{H}\), we promote \(\tau\) to a coordinate on the manifold on which the Lagrangian is defined and rewrite the Lagrangian in a reparameterization-invariant form. For a Lagrangian that is at most quadratic in the velocities, we may express it as
\begin{equation}\label{eq:reparamL}
    \mathscr{L} = \frac{1}{2\,\frac{d\tau}{d\lambda}}\left(\eta_{ab}\frac{\mathrm{DX}^{a}}{d\lambda}\frac{\mathrm{DX}^{b}}{d\lambda} -\left(\frac{d\tau}{d\lambda}\right)^{2}\phi(\mathrm{X})^{2} \right)+\mathrm{A}_{a}(\mathrm{X})\frac{\mathrm{DX}^{a}}{d\lambda},
\end{equation}
where the term linear in the velocities stands outside the prefactor, so that \(\mathscr{L}\,d\lambda\) is invariant under \(\lambda\to f(\lambda)\).
From this reparameterization-invariant Lagrangian, one immediately observes that
\begin{equation}
    \mathrm{H} = -\frac{\partial\mathscr{L}}{\partial\bigl(\frac{d\tau}{d\lambda}\bigr)}.
\end{equation}Hence, \(\mathrm{H}\) is identified as the Noether charge associated with the invariance of the Lagrangian under constant shifts of the evolution parameter, \(\tau \to \tau + \epsilon\), with \(\epsilon\) constant. Equivalently, \(\mathrm{H}\) is the generator of evolution with respect to \(\tau\). Since \(\mathrm{H}\) is obtained as the Legendre transform of \(\mathscr{L}\), it follows that \(\mathrm{H} = \mathrm{H}(\mathrm{X}^{a},\pi_{a})\). Because \(\mathrm{H}\) generates evolution in \(\tau\), we require that for an arbitrary function \(f\) on phase space
\begin{equation}\label{Eq::TauEvolution}
    \frac{df}{d\tau} = -\{\mathrm{H}, f\}
\end{equation}
for some bilinear bracket \(\{\cdot,\cdot\}\). To determine this bracket, we make use of \eqref{eq::ModifiedEL}.

Let the coordinates on phase space be denoted by \(\mathrm{Y}^{\mathrm{A}}\), where \(\mathrm{Y}^{a} = \mathrm{X}^{a}\) and \(\mathrm{Y}^{4+a} = \pi^{a}\), with \(\mathrm{A},\mathrm{B},\dots = 0,\dots,7\). We introduce the Poisson bivector \(\Omega^{\mathrm{AB}}\) (the inverse of the symplectic two-form wherever the latter exists) so that the evolution equations \eqref{Eq::TauEvolution}, when written for the phase space coordinates, take the form
\begin{equation}
    \frac{d\mathrm{Y}^{\mathrm{A}}}{d\tau} = \Omega^{\mathrm{AB}}\frac{\partial \mathrm{H}}{\partial \mathrm{Y}^{\mathrm{B}}}.
\end{equation}
From \eqref{eq::ModifiedEL} we infer that
\begin{equation}\label{eq:Omega}
    \Omega^{\mathrm{AB}}
    = 2\,\delta^{\mathrm{A}}{}_{[a}\,\delta_{4+b]}{}^{\mathrm{B}}\,\partial_{\mu}\mathrm{X}^{a}\,\xi^{b\mu}
    + 2\,\pi_{e}\,\delta^{4+a,\mathrm{A}}\,\xi_{a}{}^{\mu}\,\partial_{[\mu}\xi^{e}{}_{\nu]}\,\xi_{b}{}^{\nu}\,\delta^{4+b,\mathrm{B}}.
\end{equation}

For an arbitrary function \(f\) on phase space, we define the associated Hamiltonian vector field \(\chi_{f} := -\{f,\cdot\}\) by
\begin{equation}
    \chi_{f} = \Omega^{\mathrm{AB}}\frac{\partial f}{\partial \mathrm{Y}^{\mathrm{B}}}\frac{\partial}{\partial \mathrm{Y}^{\mathrm{A}}}.
\end{equation}
Consequently, the bracket between two functions \(f\) and \(h\) is given by
\begin{equation}
    \{f,h\} = \Omega^{\mathrm{AB}}\frac{\partial f}{\partial \mathrm{Y}^{\mathrm{A}}}\frac{\partial h}{\partial \mathrm{Y}^{\mathrm{B}}}.
\end{equation}
This bracket is the canonical Poisson bracket of the cotangent bundle \(T^{*}M\) of spacetime, written in the anholonomic momenta \(\pi_{a}=\xi_{a}{}^{\mu}p_{\mu}\), where \(p_{\mu}\) are the momenta canonically conjugate to \(x^{\mu}\). Indeed, \eqref{eq:Omega} gives \(\{\mathrm{X},\pi_{b}\}=\xi_{b}{}^{\mu}\partial_{\mu}\mathrm{X}\) for functions \(\mathrm{X}\) on spacetime and
\begin{equation}\label{eq:momentumBracket}
    \{\pi_{a},\pi_{b}\} = -C_{ab}{}^{c}\,\pi_{c},\qquad
    [\xi_{a},\xi_{b}] = C_{ab}{}^{c}\,\xi_{c},\qquad
    C_{ab}{}^{c} = -2\,\xi_{a}{}^{\mu}\xi_{b}{}^{\nu}\,\partial_{[\mu}\xi^{c}{}_{\nu]},
\end{equation}
both of which follow from \(\{x^{\mu},p_{\nu}\}=\delta^{\mu}{}_{\nu}\); equivalently, \(\Omega^{\mathrm{AB}}\) is the inverse of the canonical symplectic form \(d(\pi_{a}\xi^{a})=d\pi_{a}\wedge\xi^{a}+\pi_{a}\,d\xi^{a}\). The Jacobi identity therefore holds for every choice of \(\xi^{a}{}_{\mu}\) \cite{MarsdenRatiu1999,Woodhouse1992}. With the definition of \(\chi_{f}\) above, the Hamiltonian vector fields obey
\begin{equation}\label{eq:chiBracket}
    \chi_{\{g,h\}} = -[\chi_{g}, \chi_{h}],
\end{equation}
where \([\,,\,]\) denotes the Lie bracket of vector fields. Thus, given a set of functions \(g_{i}\) on phase space, the map \(\Pi(g)=-\chi_{g}\) is a Lie algebra homomorphism from the Poisson algebra to vector fields on phase space,
\begin{equation}
    \Pi(\{g_{i},g_{j}\}) = -\chi_{\{g_{i},g_{j}\}} = [\chi_{g_{i}},\chi_{g_{j}}] = [\Pi(g_{i}),\Pi(g_{j})].
\end{equation}

If the vector fields \(\{\chi_{g_{i}}\}_{i=1}^{n}\) form a Lie subalgebra of the Lie algebra of Hamiltonian vector fields, then
\begin{equation}
    [\chi_{g_{i}}, \chi_{g_{j}}] = f_{ij}{}^{k}\,\chi_{g_{k}}
\end{equation}
for some structure functions \(f_{ij}{}^{k}\). In this situation,
\begin{equation}
    [\chi_{g_{i}},\chi_{g_{j}}]
    = \chi_{(f_{ij}{}^{k} g_{k})}
    = -\chi_{\{g_{i},g_{j}\}},
\end{equation}
from which we conclude that, up to a constant,
\begin{equation}
    \{g_{i},g_{j}\} = -f_{ij}{}^{k}\,g_{k}.
\end{equation}
In this case the assignment \(\widehat{g}=-i\,\chi_{g}\) satisfies
\begin{equation}\label{eq:quantizationRule}
    [\widehat{g}_{i},\widehat{g}_{j}] = i\,\widehat{\{g_{i},g_{j}\}},
\end{equation}
which provides the usual canonical quantization prescription for constructing the quantum theory from the classical one \cite{Woodhouse1992,Landsman1998}.

The operators in \eqref{eq:quantizationRule} act on wavefunctions only after a polarization has been chosen \cite{Woodhouse1992,Sniatycki1980}. We use the vertical polarization of \(T^{*}M\), in which wavefunctions are functions \(\Psi(\tau;x^{\mu})\) of the evolution parameter and of the spacetime point, independent of the momenta. The Hamiltonian vector field of a function \(g\) preserves this polarization if and only if \(g\) is at most linear in the momenta,
\begin{equation}\label{eq:linearObservable}
    g = v^{a}(x)\,\pi_{a} + w(x).
\end{equation}
Its components along the momenta then annihilate \(\Psi\), its components along spacetime are independent of the momenta, and it acts on \(\Psi\) through the spacetime vector field \(v^{\mu}=v^{a}\xi_{a}{}^{\mu}\). For such observables the assignment \(\widehat{g}=-i\,\chi_{g}\) therefore reads
\begin{equation}\label{eq:linearOperator}
    \widehat{g} = -i\,v^{\mu}\partial_{\mu} + w,
\end{equation}
and it is in this form that we use it below; the reduction of \eqref{eq:pihatFull} to \eqref{eq:pihat} in Sec.~\ref{sec:group} is an example. The operator \eqref{eq:linearOperator} is symmetric with respect to a measure \(\mu\,d^{4}x\) if and only if \(\partial_{\mu}(\mu\,v^{\mu})=0\). For the generators of isometries, for which \(v^{\mu}\) is a Killing field, this holds with \(\mu=\sqrt{g}\):
\begin{equation}
    \partial_{\mu}\bigl(\sqrt{g}\,\chi_{g_{i}}^{\mu}\bigr) = 0.
\end{equation}
Observables of higher order in the momenta, in particular the Hamiltonian, do not preserve the polarization. We define their operators as the corresponding polynomials in the operators \eqref{eq:linearOperator}. This is a prescription, and other prescriptions differ from it by terms of order \(\hbar^{2}\); geometric quantization, for example, treats the kinetic energy with the Blattner--Kostant--Sternberg pairing, which in general adds a multiple of the scalar curvature \cite{Woodhouse1992,Sniatycki1980}. We return to this freedom in Sec.~\ref{sec:stationary}.

In the time-independent backgrounds of Secs.~\ref{sec:qmgrav} and \ref{sec:applications}, the generator of time translations, \(-i\,\xi_{(0)}{}^{\mu}\partial_{\mu}\), commutes with the Hamiltonian. We work in its eigenspaces, \(\Psi=e^{-iex^{0}}\psi(\tau;x^{i})\), labelled by the Killing energy \(e\) of Sec.~\ref{sec:stationary}; the spatial generators act on \(\psi\) within each such sector, and the inner product on a sector is \cite{DeWitt1957,Podolsky1928}
\begin{equation}\label{simpleInnerProduct}
    \langle \Phi_{a} | \Phi_{b} \rangle
    = \int \sqrt{g}\,d^{3}x\,\Phi_{a}^{\star}\Phi_{b},
\end{equation}
where
\begin{equation}\label{eq:measure3}
    d^{3}x = \frac{1}{3!}\,\xi_{(0)}{}^{\mu}\,\epsilon_{\mu\nu\alpha\beta}\,dx^{\nu}\wedge dx^{\alpha}\wedge dx^{\beta},
\end{equation}
with \(\epsilon_{\mu\nu\alpha\beta}\) the Levi-Civita symbol. Because this three-form is the contraction of the coordinate volume form with the time-translation field \(\xi_{(0)}\), rather than with a unit normal, it is closed and invariant under the flow of \(\xi_{(0)}\). The integral \eqref{simpleInnerProduct} is therefore independent of the slice \(x^{0}=\text{const.}\) on which it is evaluated, and no time coordinate is distinguished: a change of slice, \(x^{0}\to x^{0}+f(x^{i})\), acts on a sector as \(\psi\to e^{ief}\psi\) together with \(\mathrm{B}_{j}\to\mathrm{B}_{j}-\partial_{j}f\) (Sec.~\ref{sec:stationary}) and leaves \eqref{simpleInnerProduct} invariant. (With a unit normal in place of \(\xi_{(0)}\), the measure would acquire the factor \((1-\mathrm{B}_{j}\mathrm{B}^{j})^{1/2}\) in the stationary case, and the operators of Sec.~\ref{sec:stationary} would not be symmetric.) Generators that do not commute with \(\xi_{(0)}\), such as boosts in Minkowski spacetime, map one sector into another; they act on the space of wavefunctions \(\Psi(\tau;x^{\mu})\) on spacetime and play no role in the time-independent applications below. In this framework, the quantum mechanical operator \(\widehat{g}_{i}\) associated with a classical observable \(g_{i}\) of the form \eqref{eq:linearObservable} is given by
\begin{equation}
    \widehat{g}_{i} = -i\,\chi_{g_{i}}.
\end{equation}

\section{Quantum mechanics in a gravitational background}\label{sec:qmgrav}

In this section we demonstrate how canonical quantization can be implemented in a curved spacetime admitting a timelike translation symmetry, building on the ideas developed in the previous section. Quantum mechanics in stationary gravitational fields has a long history, ranging from the \(3+1\) description of stationary metrics \cite{LandauLifshitzCTF,ADM2008} and gravitomagnetic analogues of electromagnetism \cite{LyndenBellNouriZonoz1998} to gravitational effects in neutron interferometry \cite{COW1975} and the predicted curvature shifts of atomic spectra \cite{Parker1980}; our aim here is to show how these features arise from the construction of Sec.~\ref{sec:dynamics}.

The Lagrangian for a point particle propagating in a gravitational field is given by
\begin{equation}\label{eq:particleLagrangian}
    \mathscr{L} = \frac{1}{2\,\frac{d\tau}{d\lambda}}
    \left(
        \eta_{ab}\,\frac{\mathrm{D}X^{a}}{d\lambda}\frac{\mathrm{D}X^{b}}{d\lambda}
        -\left(\frac{d\tau}{d\lambda}\right)^{2}\phi^{2}
    \right).
\end{equation}
When the spacetime admits time translation symmetry, one has
\[
\frac{\mathrm{D}X^{(0)}}{d\tau} = \text{const.},
\]
and in coordinates adapted to this symmetry all physical quantities are independent of the coordinate time. In such coordinates, the vector fields generating translations, together with their dual one-forms, take the form
\begin{equation}
    \begin{aligned}
        \xi_{(0)}{}^{\mu} &= \delta_{0}^{\mu},\quad 
        \xi_{(i)}{}^{\mu} = \xi_{(i)}{}^{j}\bigl(\delta_{j}^{\mu}-\mathrm{B}_{j}\delta_{0}{}^{\mu}\bigr),\\[4pt]
        \xi^{(0)}{}_{\mu} &= \delta^{0}_{\mu} + \mathrm{B}_{j}\,\delta^{j}_{\mu},\quad
        \xi^{(i)}{}_{\mu} = \xi^{(i)}{}_{j}\,\delta^{j}_{\mu},
    \end{aligned}
\end{equation}
where the last line defines the corresponding dual one-forms, \(\xi^{(i)}{}_{j}\) denotes the inverse of the spatial matrix \(\xi_{(i)}{}^{j}\), and one verifies directly that \(\xi^{a}{}_{\mu}\,\xi_{b}{}^{\mu}=\delta^{a}{}_{b}\).

In this situation the dynamics becomes effectively three-dimensional. We can therefore introduce the reduced (effective) Lagrangian
\begin{equation}
    \mathscr{L}_{\text{eff}} = \frac{1}{2\,\frac{d\tau}{d\lambda}}
    \left(
        \delta_{ij}\,\frac{\mathrm{D}X^{(i)}}{d\lambda}\frac{\mathrm{D}X^{(j)}}{d\lambda}
        -2\left(\frac{d\tau}{d\lambda}\right)^{2}\mathrm{V}
    \right),
\end{equation}
where \(\phi^{2} = 1 + 2\mathrm{V}\), and \(\mathrm{V}\) is an effective potential describing the dynamics of the spatial variables \(\mathrm{X}^{(i)}\). It is important to emphasize that, since the \(\mathrm{X}^{(i)}\) transform as scalar fields under general coordinate transformations, the above Lagrangian is invariant under arbitrary coordinate changes.

\subsection{Group manifolds}\label{sec:group}
We first consider quantization in the special case where \(\mathrm{V} = 0\) and the quantities \(\frac{\mathrm{D}X^{(i)}}{d\tau}\) are constants of motion. This occurs provided
\begin{equation}
    2\partial_{[i}\xi^{(k)}{}_{j]} = -\alpha\,\mathfrak{C}^{k}{}_{lm}\,\xi^{(l)}{}_{i}\xi^{(m)}{}_{j},
\end{equation}
for some totally antisymmetric structure constants \(\mathfrak{C}_{kij}\). Imposing spherical symmetry fixes these constants to
\[
\mathfrak{C}_{ijk} = \epsilon_{ijk},
\]
where \(\epsilon_{ijk}\) is the Levi-Civita symbol. We also have \(\mathrm{B}_{j}=0\). From the analysis in the previous section, it follows that in this case the Poisson brackets of the canonical momenta close according to
\begin{equation}\label{eq:su2bracket}
    \left\{\pi_{(i)},\pi_{(j)}\right\} = -\alpha\,\epsilon_{ij}{}^{k}\,\pi_{(k)},
\end{equation}
since by \eqref{eq:momentumBracket} the fields obey \([\xi_{(i)},\xi_{(j)}]=\alpha\,\epsilon_{ij}{}^{k}\xi_{(k)}\).
Since the canonical momenta thus form a (finite-dimensional) Lie algebra, the associated quantum operators can be represented as
\begin{equation}
    \widehat{\pi}_{(i)} = -i\,\chi_{\pi_{(i)}},
\end{equation}
where \(\chi_{\pi_{(i)}}\) denotes the Hamiltonian vector field generated by \(\pi_{(i)}\). Explicitly,
\begin{equation}\label{eq:pihatFull}
    \widehat{\pi}_{(i)}
    = -i\,\xi_{(i)}{}^{j}\,\partial_{j}\mathrm{X}^{(k)}\frac{\partial}{\partial \mathrm{X}^{(k)}}
      - i\,\alpha\,\pi_{j}\,\epsilon_{ik}{}^{j}\,\frac{\partial}{\partial \pi_{k}}.
\end{equation}

On wavefunctions in the vertical polarization of Sec.~\ref{sec:hamiltonian}, \(\Psi = \Psi(\tau, x^{i})\), which are independent of the momenta, the second term drops out and the above expression reduces to
\begin{equation}\label{eq:pihat}
    \widehat{\pi}_{(i)} = -i\,\xi_{(i)}{}^{j}\,\partial_{j}.
\end{equation}
From the classical brackets
\[
\{\mathrm{X}^{(i)},\pi^{(j)}\} = \xi^{(j)k}\,\partial_{k}\mathrm{X}^{(i)},
\]
it is evident that in the corresponding quantum theory the operator \(\widehat{\mathrm{X}}^{(i)}\) acts by multiplication by \(\mathrm{X}^{(i)}\).

The Hamiltonian operator is then given by
\begin{equation}
    \widehat{\mathrm{H}}\Psi = \frac{1}{2}\,\widehat{\pi}^{(i)}\widehat{\pi}_{(i)}\Psi = i\,\partial_{\tau}\Psi.
\end{equation}
Using the relation
\[
\partial_{i}\bigl(\sqrt{g}\,\xi_{(k)}{}^{i}\bigr) = 0,
\]
we obtain the Schr\"odinger equation in curved space in the form
\begin{equation}
    i\,\partial_{\tau}\Psi
    = -\frac{1}{2}\,\xi_{(i)}{}^{j}\,\partial_{j}
      \Bigl(\xi^{(i)k}\,\partial_{k}\Psi\Bigr),
\end{equation}
which, by virtue of \(\partial_{i}(\sqrt{g}\,\xi_{(k)}{}^{i})=0\), equals \(-\frac{1}{2}\Delta_{g}\Psi\), with \(\Delta_{g}\) the Laplace--Beltrami operator of the spatial metric. Canonical and path-integral quantizations on curved manifolds generally produce, in addition, a term proportional to \(\hbar^{2}\mathcal{R}\), with \(\mathcal{R}\) the scalar curvature, whose coefficient depends on the ordering or time-slicing prescription \cite{DeWitt1957,kleinert2006path}; in the present construction the operators are fixed by the Hamiltonian vector fields, and no such term appears. The same operator, with no curvature term, follows from Kleinert's nonholonomic mapping of the flat-space path integral, in which the Jacobian of the non-integrable frame cancels DeWitt's term \cite{Kleinert1997,kleinert2006path}. This does not exclude adding such a term by hand. On a group manifold \(\mathcal{R}\) is constant, so a term proportional to \(\hbar^{2}\mathcal{R}\) would only shift all energies by the same amount.

\subsection{Static spacetimes}\label{sec:static}
We now consider the case in which \(\mathrm{B}_{j}=0\) while \(\mathrm{V}\neq 0\) and the quantities \(\frac{\mathrm{D}X^{(i)}}{d\tau}\) are not necessarily conserved. In this situation, the canonical momenta no longer close under the Lie bracket to form a Lie algebra. Nevertheless, the operators \(\widehat{\pi}_{(i)} = -i\,\xi^{(i)j}\partial_{j}\) still furnish a representation of the Lie algebra generated by the classical quantities \(\pi_{(i)}\), with the commutator serving as the Lie product. However, they cease to be Hermitian with respect to the inner product \eqref{simpleInnerProduct}, since
\[
\partial_{j}\bigl(\sqrt{g}\,\xi_{(i)}{}^{j}\bigr)\neq 0.
\]
We can restore Hermiticity by appropriately modifying the inner product.

To motivate this modification, let us examine the simpler case of a particle moving in flat spacetime under the influence of a potential \(\mathrm{V}(x^{0},\vec{x})\), assuming the existence of time-translation symmetry. In coordinates adapted to this symmetry, \(\mathrm{V} = \mathrm{V}(\vec{x})\), and the equations of motion are
\begin{equation}
    \frac{d^{2}x^{i}}{d\tau^{2}}=-\kappa^{2}\partial^{i}\mathrm{V},
    \qquad
    \frac{d^{2}x^{0}}{d\tau^{2}}=0.
\end{equation}
In this setting we identify the momenta as
\begin{equation}
    p^{a} = \xi^{a}{}_{\mu}\frac{dx^{\mu}}{d\tau},
\end{equation}
with \(\xi^{a}{}_{\mu}=\delta^{a}{}_{\mu}\). The vector fields generating spacetime translations are then \(\xi_{a}{}^{\mu} = \delta_{a}{}^{\mu}\).

We can reinterpret these equations as describing geodesic motion in a curved spacetime by defining
\begin{equation}\label{eq:phiV}
    \phi^{2} = 1 + 2\mathrm{V},
\end{equation}
introducing, along each worldline \(x^{\mu}(\tau)\), a new parameter \(\lambda\) defined by
\[
\frac{d\lambda}{d\tau} = \phi^{2}\bigl(x(\tau)\bigr),\qquad
\lambda(\tau)=\int^{\tau}\phi^{2}\bigl(x(\tau')\bigr)\,d\tau',
\]
so that \(\phi\) enters as a function of \(\tau\) through \(x(\tau)\); since \(\phi\) depends on position, this reparametrization differs from one worldline to another, and it is the choice of the arbitrary parameter of \eqref{eq:reparamL} for which the equations of motion take geodesic form. Exploiting the conserved quantity
\begin{equation}
    \kappa^{2} = -\frac{1}{\phi^{2}}\eta_{\mu\nu}\frac{dx^{\mu}}{d\tau}\frac{dx^{\nu}}{d\tau}
\end{equation}
we rewrite the equations of motion in the form
\begin{equation}\label{eq:geodesicConformal}
\frac{d^{2}x^{\mu}}{d\lambda^{2}}
+ \frac{\partial_{\rho}\phi^{2}}{\phi^{2}}
\left\{
\delta^{\mu}{}_{(\alpha}\delta_{\nu)}{}^{\rho}
- \frac{1}{2}\eta^{\mu\rho}\eta_{\alpha\nu}
\right\}
\frac{dx^{\alpha}}{d\lambda}\frac{dx^{\nu}}{d\lambda}
= 0,
\end{equation}
which is the geodesic equation on a spacetime equipped with the conformally flat metric
\[
\tilde{g}_{\mu\nu} = \phi^{2}\eta_{\mu\nu}.
\]
This is the geometric form of Nordstr\"om's scalar theory of gravity \cite{Deruelle2011}, not the weak-field metric of general relativity. The two agree at Newtonian order, where the motion of slow particles is fixed by \(\tilde{g}_{00}=-(1+2\mathrm{V})\) alone. They differ in the spatial part: writing \(d\tilde{s}^{2}=-(1+2\Phi)\,dt^{2}+(1-2\gamma\Phi)\,\delta_{ij}dx^{i}dx^{j}+\mathcal{O}(\Phi^{2})\), general relativity has \(\gamma=1\) \cite{Will2014}, while the metric above has \(\gamma=-1\) \cite{Deruelle2011}. The difference appears at post-Newtonian order and in the propagation of light, which is not deflected in a conformally flat metric. The weak-field metric of general relativity is covered by the general static case below, with \(\phi^{2}=1+2\Phi\) and non-trivial spatial one-forms,
\[
g_{ij}=\xi^{(k)}{}_{i}\,\xi_{(k)j}=(1-4\Phi)\,\delta_{ij}+\mathcal{O}(\Phi^{2}),
\]
for which the requirements of Sec.~\ref{sec:applications} give \(\xi_{(i)}=(1+2\Phi)\,\partial_{i}+\mathcal{O}(\Phi^{2})\). The flat-spacetime example serves to motivate the modified inner product below.

The vector fields generating translations remain unchanged in this geometric reformulation. What does change are the one-forms dual to these vector fields, which become
\[
\tilde{\xi}^{a}{}_{\mu} = \phi^{2}\delta^{a}{}_{\mu}.
\]
The momenta are now given by
\[
p^{a} = \tilde{\xi}^{a}{}_{\nu}\frac{dx^{\nu}}{d\lambda},
\]
so that, numerically, they coincide with the momenta defined in the original flat-spacetime description. Since the underlying physics is identical regardless of whether we interpret the dynamics as geodesic motion in a curved spacetime or as non-geodesic motion in flat spacetime, we expect the associated quantum theory to be independent of the chosen viewpoint.

If, in the curved-spacetime description, we retain the inner product defined in the previous section, the operators \(\widehat{\pi}_{(i)}\) fail to be Hermitian. To ensure their Hermiticity, we must instead employ the modified inner product
\[
\langle\Phi_{a}|\Phi_{b}\rangle
= \int d^{3}x\,\sqrt{\tilde{g}}\,\phi^{-4}\,\Phi_{a}^{\star}\Phi_{b},
\]
where \(\sqrt{\tilde{g}}=\phi^{4}\) is the four-dimensional density, so that the measure is the flat one, since
\[
\partial_{\mu}\left(\sqrt{\tilde{g}}\phi^{-4}\xi_{(i)}{}^{\mu} \right)=0.
\]

With this choice, the resulting quantum theory is precisely equivalent to that obtained from the original flat-spacetime formulation.

Generalising this example, we postulate that, when the condition  
\[
\partial_{\mu}\bigl(\sqrt{g}\,\varphi^{2}\,\xi_{(i)}{}^{\mu}\bigr)=0
\]  
is satisfied, the appropriate inner product to employ is
\begin{equation}\label{eq:weightedIP}
  \langle\Phi_{a}|\Phi_{b}\rangle
= \int d^{3}x\,\sqrt{{g}}\,\varphi^{2}\,\Phi_{a}^{\star}\Phi_{b}.
\end{equation}
Adopting the spacetime metric of the form \(g_{\mu\nu}=\xi^{a}{}_{\mu}\,\xi_{a\nu}\), the Schr\"odinger equation in static spacetimes can be written as
\begin{equation}\label{eq:staticSchrodinger}
    \begin{aligned}
    i\,\partial_{\tau}\Psi=&\left(\frac{1}{2}\delta_{ij}\widehat{\pi}^{(i)}\widehat{\pi}^{(j)} +\mathrm{V}\right)\Psi  \\
    =& -\frac{1}{2}\,\Delta_{g}\Psi
      + \mathrm{V}\,\Psi
      - \frac{1}{\varphi}\,\partial_{\lambda}\varphi\, g^{\lambda\nu}\partial_{\nu}\Psi.
      \end{aligned}
\end{equation}
Here \(\varphi^{2}\) is the weight that renders the momentum operators Hermitian; in the example above it equals \(\phi^{-4}\) relative to \(\sqrt{\tilde{g}}\). This expression does not coincide with the Schr\"odinger equation that would be obtained by a straightforward application of the minimal substitution prescription \cite{DeWitt1957}: the final term, a first-order derivative proportional to the gradient of \(\varphi\), is absent in the latter. The physical content of this difference is made explicit at the end of Sec.~\ref{sec:stationary}.

\subsection{Stationary spacetimes}\label{sec:stationary}

We are now in a position to formulate quantum mechanics in a completely general, time-independent gravitational background. Concretely, we allow for \(\mathrm{B}_{j} \neq 0\) with non-vanishing curl, \(\partial_{[i}\mathrm{B}_{j]} \neq 0\). Along the worldline of a particle, one can locally introduce a family of hypersurfaces \(\mathrm{S}(x) = \text{const.}\) such that the tangent vector to the worldline is everywhere normal to these hypersurfaces. The momentum of the particle can then be expressed as
\begin{equation}
    p^{a} = \xi^{a\mu}\,\partial_{\mu}\mathrm{S}.
\end{equation}

In coordinates adapted to the timelike Killing field associated with time-translation symmetry, conservation of the temporal component \(p^{(0)}\) implies
\begin{equation}
    \partial_{0}\mathrm{S} = e,
\end{equation}
where \(e\) is a constant identified with the conserved energy of the particle. It follows that the components of the momentum associated with spatial translations take the form
\begin{equation}
    p^{(i)} = \xi^{(i)j}\bigl(\partial_{j}\mathrm{S} + e\,\mathrm{B}_{j}\bigr).
\end{equation}
Thus, \(\mathrm{B}_{j}\) plays a role analogous to the magnetic vector potential in electromagnetism, while the constant \(e\) plays a role analogous to the electric charge. This is the familiar gravitomagnetic potential of stationary spacetimes \cite{LandauLifshitzCTF,LyndenBellNouriZonoz1998}, which here enters the quantum theory through minimal coupling with a charge equal to the conserved energy.

In the corresponding quantum theory, the spatial momentum operators become
\begin{equation}
    \widehat{\pi}_{(i)} = -i\,\xi_{(i)}{}^{j}\bigl(\partial_{j} + i\,e\,\mathrm{B}_{j}\bigr),
\end{equation}
and the Schr\"odinger equation for a particle in a stationary gravitational field takes the form
\begin{equation}\label{SchroEqOnStationarySpaces}
    \begin{aligned}
        i\,\partial_{\tau}\Psi
        ={}&\left(\frac{1}{2}\,\delta_{ij}\,\widehat{\pi}^{(i)}\widehat{\pi}^{(j)} + \mathrm{V}\right)\Psi \\
        ={}& -\frac{1}{2\sqrt{g}}\,\mathfrak{D}_{j}\bigl(\sqrt{g}\,\mathfrak{D}^{j}\Psi\bigr)
            + \mathrm{V}\,\Psi
            - \frac{1}{2\varphi^{2}}\,\partial^{j}\varphi^{2}\,\mathfrak{D}_{j}\Psi,
    \end{aligned}
\end{equation}
where \(\mathfrak{D}_{j} = \partial_{j} + i\,e\,\mathrm{B}_{j}\) is the gauge-covariant spatial derivative, and spatial indices are raised with the spatial metric
\begin{equation}
    g^{ij} = \xi_{(k)}{}^{i}\,\xi^{(k)j}.
\end{equation}

\paragraph{Relation to the Klein--Gordon equation and to ordering ambiguities.}
Combined with the time-translation part of the Hamiltonian, as in Eq.~\eqref{eq:stationaryTime} below, Eq.~\eqref{SchroEqOnStationarySpaces} on a sector of Killing energy \(e\) becomes
\begin{equation}\label{eq:KGform}
    \frac{1}{\varphi^{2}\sqrt{g}}\,\mathfrak{D}_{j}\bigl(\varphi^{2}\sqrt{g}\,g^{jk}\,\mathfrak{D}_{k}\psi\bigr) + \bigl(e^{2}-\phi^{2}\bigr)\psi = 0,
\end{equation}
where \(\phi^{2}=1+2\mathrm{V}\) is the conformal factor relating \(g_{\mu\nu}\) to the physical metric \(\tilde{g}_{\mu\nu}=\phi^{2}g_{\mu\nu}\). When the weight equals the conformal factor, \(\varphi=\phi\), Eq.~\eqref{eq:KGform} is the Klein--Gordon equation \((\tilde{\Box}-1)\Psi=0\) for \(\Psi=e^{-iex^{0}}\psi\), minimally coupled to \(\tilde{g}_{\mu\nu}\), and the measure \(\sqrt{g}\,\varphi^{2}d^{3}x\) is the Klein--Gordon measure on the sector, up to the factor \(2e\). When they differ, the function \(\tilde{\Psi}=u\Psi\), with \(u=\varphi/\phi\), satisfies
\begin{equation}\label{eq:KGU}
    \bigl(\tilde{\Box}-1-\mathrm{U}\bigr)\tilde{\Psi}=0,\qquad \mathrm{U}=\frac{\tilde{\Box}u}{u},
\end{equation}
and \(\int\sqrt{g}\,\varphi^{2}|\psi|^{2}d^{3}x=\int\sqrt{g}\,\phi^{2}|u\psi|^{2}d^{3}x\). Equivalently, the unitary map \(\Psi\to\varphi\Psi\) brings the operator of \eqref{eq:staticSchrodinger} to the form \(-\tfrac12\Delta_{g}+\mathrm{V}+\tfrac{\hbar^{2}}{2}\,\Delta_{g}\varphi/\varphi\). Relative to minimal coupling in the physical metric, the construction therefore adds a single potential, which enters the energy as \(\hbar^{2}\mathrm{U}/2m\) and is determined by the translation fields through the weight \(\varphi\). It does not show that other terms of this order are excluded; any such term could be added by hand. What it does is tie them to a geometric datum, the choice of translation fields, which we fix in Sec.~\ref{sec:applications}. Whether the resulting terms are realised in nature is a question for observation. For the weak-field metric of general relativity, the fields of Sec.~\ref{sec:static} have \(u=1+\Phi+\mathcal{O}(\Phi^{2})\) and \(\mathrm{U}=\nabla^{2}\Phi=4\pi\mathscr{G}\rho\): zero in vacuum and, for a neutron in matter of terrestrial density, an energy of about \(10^{-45}\,\mathrm{eV}\), some 31 orders of magnitude below the \(10^{-14}\,\mathrm{eV}\) energy scale reached by gravity-resonance spectroscopy of ultracold neutrons \cite{Jenke2014}. Equation~\eqref{eq:KGU} has the form of a non-minimal coupling, with \(\mathrm{U}\) in place of \(\xi\mathcal{R}\), where \(\mathcal{R}\) is the scalar curvature of \(\tilde{g}_{\mu\nu}\) \cite{BirrellDavies1982,ParkerToms2009}, and at this order \(\mathrm{U}=\mathcal{R}/2\), since \(\mathcal{R}=8\pi\mathscr{G}\rho\) for non-relativistic matter. But \(\mathrm{U}\) is not a curvature coupling: in the Schwarzschild exterior \(\mathcal{R}=0\), whereas the frame selected there has \(\mathrm{U}\neq0\) (Sec.~\ref{sec:spherical}). The potential is fixed by the translation fields, not by the curvature.

\section{Applications}\label{sec:applications}

As stated earlier, although the translational vector fields \(\{\xi_{a}\}\) can be employed as a non-holonomic basis---by virtue of being linearly independent and by defining the spacetime metric through the requirement that they form an orthonormal set with respect to it---they do not constitute arbitrary tetrads. This is evident from the fact that only those sets of \(\{\xi_{a}\}\) related by global Lorentz transformations, in conjunction with general diffeomorphisms, lead to an identical Hamiltonian. The condition
\begin{equation}\label{eq:hermiticity}
    \partial_{\mu}\left(\sqrt{g}\,\varphi^{2}\,\xi_{a}{}^{\mu} \right) = 0,
\end{equation}
which is required for the momentum operator to be Hermitian, does not uniquely determine the fields \(\{\xi_{a}\}\). In generic spacetimes, these vector fields do not generate isometries, and hence the Killing condition (which uniquely fixes them on group manifolds) cannot be imposed.

\paragraph{Selecting the translation fields.}
Condition~\eqref{eq:hermiticity} leaves part of the frame free. In flat space it also admits frames that rotate steadily about one axis, which satisfy~\eqref{eq:hermiticity} but are not Cartesian, and for spherical symmetry it leaves the twist \(h/f\) of the frames~\eqref{SpecialTVF} below undetermined. We fix the remaining freedom by four requirements that apply equally to a test particle and to a minisuperspace model. Both are described by Lagrangians of the form~\eqref{eq:particleLagrangian}, so both are invariant under
\begin{equation}\label{eq:rescaling}
\big(g,\;\phi^2,\;d\tau\big)\;\to\;\big(\vartheta^2g,\;\vartheta^{-2}\phi^2,\;\vartheta^2d\tau\big),
\end{equation}
which is Eq.~\eqref{eq:lapseRescaling} in the minisuperspace case. Only the combination \(\phi^2g\) is invariant; for a test particle it is the physical metric \(\tilde g\). Choosing \(\vartheta\), a lapse gauge in minisuperspace or a conformal split \(\tilde g=\phi^2g\) for a particle, is therefore part of choosing the translation fields.
\begin{itemize}
\item[(R1)] \emph{Completeness.} The translation fields generate complete flows, so that the translations form a group and the operators \(-i\xi_a\) are self-adjoint.
\item[(R2)] \emph{Gauge from symmetry.} \(\vartheta\) is chosen so that the symmetry generators of the Lagrangian that act without fixed points have unit norm.
\item[(R3)] \emph{As Cartesian as the gauge allows.} In that gauge the remaining translation fields are Cartesian if configuration space is flat and complete. They are conformally Cartesian, that is, the Cartesian fields of a flat metric in the same conformal class rescaled to unit norm, if configuration space is conformal to a flat metric by a factor regular everywhere on it. They are the left-invariant fields of a group acting simply transitively by isometries if configuration space is a group manifold. Otherwise they are fixed by~\eqref{eq:hermiticity} together with the requirement that the totally antisymmetric part of their structure functions, \(\mathcal{A}=\tfrac16\epsilon^{abc}C_{abc}\), be constant.
\item[(R4)] \emph{Reduction.} A model obtained by symmetry reduction or truncation inherits the translation fields of the model from which it is obtained.
\end{itemize}
(R1) turns the Hermiticity condition of Sec.~\ref{sec:hamiltonian} into a statement about self-adjoint operators, and it is implicit in the premise of Sec.~\ref{sec:lagrangian} that Cartesian coordinates provide a globally valid chart. (R2) extends the normalisation of symmetry generators used in Sec.~\ref{sec:minisuperspace}. In a static spacetime it sets \(\phi^2=-\tilde g_{00}\), so that \(g\) is ultrastatic with the optical metric as its spatial part; the flat-spacetime example of Sec.~\ref{sec:static} is the case in which the optical metric is flat. (R3) gives the Cartesian translations of flat space and the left-invariant fields of Sec.~\ref{sec:group}. On \(S^3\) the conformally Cartesian frame obtained by stereographic projection is singular at one point, so the group-manifold clause applies there. In three dimensions,~\eqref{eq:hermiticity} and the last clause of (R3) supply four conditions for the three rotational degrees of freedom of the frame and the weight \(\varphi\). (R2) does not fix \(\vartheta\) when the Lagrangian has no symmetry acting without fixed points, as for a particle in a spacetime without a timelike Killing field or for a minisuperspace without symmetries, nor where the norm of the generator vanishes, as on the ergosurface of the Kerr spacetime (Sec.~\ref{sec:kerr}). An additional gauge condition is then required; we do not consider that case here. The tunnelling probabilities of Secs.~\ref{sec:spherical} and \ref{sec:kerr} depend only on the effectively one-dimensional near-horizon sector, and Sec.~\ref{sec:spherical} shows that two different frames give the same result there; the requirements matter mainly for quantities evaluated away from the horizon.

\subsection{Spherically symmetric case}\label{sec:spherical}
In addition to time-translation invariance, let us now impose spherical symmetry. Under this assumption, and up to a coordinate transformation, the spatial translation vector fields take the form
\begin{equation}\label{SpecialTVF}
   \xi_{(i)}{}^{j} \;=\; \frac{1}{f(r)^{2}+h(r)^{2}}
   \left[f(r)\,\delta_{i}{}^{j} + h(r)\,\epsilon_{ik}{}^{j}\,n^{k}\right],
\end{equation}
where \(f(r)\) and \(h(r)\) are arbitrary functions of the radial coordinate \(r\), \(\delta_{i}{}^{j}\) is the Kronecker delta, \(\epsilon_{ik}{}^{j}\) is the Levi-Civita symbol, and \(n^{k}\) denotes the radial unit vector.

The spatial metric associated with these vector fields is then given by
\begin{equation}
    g^{ij} \;=\; \frac{1}{f^{2}+h^{2}}\left(\mathrm{P}^{ij} + \frac{f^{2}}{f^{2}+h^{2}}\,n^{i}n^{j} \right),
\end{equation}
where \(\mathrm{P}^{ij}\) denotes the projector orthogonal to \(n^{i}\).

From the conservation equation
\begin{equation}
    \partial_{j}\!\left(\sqrt{g}\,\varphi^{2}\,\xi_{(i)}{}^{j}\right)=0,
\end{equation}
it follows that
\begin{equation}\label{eq:weightfh}
    \varphi(r)^{2} \;=\; \frac{1}{f(r)^{2}+h(r)^{2}}.
\end{equation}

In this spherically symmetric setting, the Schr\"odinger equation becomes
\begin{equation}
    i\,\partial_{\tau}\Psi
    \;=\;
    -\frac{f\,\varphi^{2}}{2}\,\partial_{i}\!\left(f\,\varphi^{2}n^{i}\,\partial_{r}\Psi\right)
    -\frac{f\,\varphi^{2}}{2}\,\partial_{i}\!\left(f^{-1}\mathrm{P}^{ij}\partial_{j}\Psi \right)
    + \mathrm{V}\,\Psi.
\end{equation}

Restricting to the monopole sector \(l=0\), i.e., to spherically symmetric wavefunctions \(\Psi=\Psi(r)\), this reduces to
\begin{equation}
    \mathrm{E}_{N}\,\Psi(r)
    \;=\;
    -\frac{f\,\varphi^{2}}{2}\,\partial_{i}\!\left(f\,\varphi^{2}n^{i}\,\partial_{r}\Psi(r)\right)
    + \mathrm{V}\,\Psi(r),
\end{equation}
where \(\mathrm{E}_{N}\) denotes the corresponding energy eigenvalue.

Defining the radial function \(\chi(r) = r\,\Psi(r)\) and the tortoise-like radial derivative \(\partial_{r_{*}} = f\,\varphi^{2}\,\partial_{r}\), and introducing the effective potential
\[
\mathrm{V}_{\text{eff}}(r) \;=\; \mathrm{V}(r)
\;+\;
\frac{f\,\varphi^{2}}{2r}\,\partial_{r}\!\left(f\,\varphi^{2}\right),
\]
the radial equation can be recast in the compact form
\begin{equation}\label{eq:radialEq}
    \partial_{r_{*}}^{2}\chi
    + 2\bigl(\mathrm{E}_{N} - \mathrm{V}_{\text{eff}}\bigr)\,\chi \;=\; 0.
\end{equation}
For particles whose worldlines correspond to geodesics on group manifolds, one has \(\varphi = 1\). Consequently, the potential term vanishes, \(\mathrm{V}(r) = 0\). Furthermore, from the commutation relations among the operators \(\widehat{\pi}_{(i)}\), it follows that
\[
f^{2} = 1 - \frac{\alpha^{2}}{4}\,r^{2}, 
\qquad
h = \frac{\alpha}{2}\,r.
\] 
In this case the spatial sections are compact (\(r\le 2/\alpha\), the three-sphere of the group manifold \(SU(2)\)), and consequently both the energy and the momentum of the particle are quantized.

For particles whose worldlines can be regarded as geodesics in Schwarzschild spacetime, the metric \(g_{\mu\nu}\) constructed from the translational 1-forms is conformally related to the Schwarzschild metric \(\tilde{g}_{\mu\nu}\) via
\[
\tilde{g}_{\mu\nu} = \phi^{2} g_{\mu\nu}, 
\]
with \(\varphi^{2} = \phi^{2} = 1 - \frac{2 \mathscr{G} \mathrm{M}}{r}\) and \(f = 1\), so that \eqref{eq:weightfh} gives \(h^{2}=2\mathscr{G}\mathrm{M}/(r-2\mathscr{G}\mathrm{M})\). In this setting, the corresponding effective potential takes the form
\begin{equation}\label{eq:VeffTwisted}
    \mathrm{V}_{\text{eff}}(r) 
    = -\frac{\mathscr{G} \mathrm{M}}{r}
      + \frac{\mathscr{G} \mathrm{M}}{r^{3}}
        \left(1 - \frac{2 \mathscr{G} \mathrm{M}}{r} \right).
\end{equation}
When
\begin{equation}\label{eq:stationaryTime}
    i\partial_{\tau}\Psi = -\frac{1}{2}\Big\{\big(\xi_{(0)}{}^{\mu}\partial_{\mu}\big)^{2}\Psi + \Psi\Big\},
\end{equation}
i.e. in the case of stationary states, one has \(e = \sqrt{2\mathrm{E}_{\mathrm{N}} + 1} \equiv \omega\), so that stationary states depend on the Killing time \(t\equiv x^{0}\) through the factor \(e^{-i\omega t}\).
In the near-horizon regime, \(r \to 2 \mathscr{G} \mathrm{M}\), one obtains \(\mathrm{V}_{\text{eff}}(r) \to -\tfrac{1}{2}\). In this limit, the radial part of the mode function behaves as
\begin{equation}\label{eq:branchpoint}
    \chi \sim \left(r - 2 \mathscr{G} \mathrm{M} \right)^{\pm 2 i \mathscr{G} \mathrm{M} \omega},
\end{equation}
indicating that the event horizon constitutes a branch point of the wavefunction. Since the Schwarzschild time \(t\) is itself singular at the horizon, the continuation must be performed at fixed advanced time \(v=t+r_{*}\), with \(r_{*}=2\mathscr{G}\mathrm{M}\ln|r-2\mathscr{G}\mathrm{M}|+\dots\), which is regular there \cite{DamourRuffini1976,Sannan1988}. Including the time dependence, the outgoing mode reads
\begin{equation}
    \Psi_{\text{out}} \sim e^{-i\omega t+i\omega r_{*}} = e^{-i\omega v}\left(r - 2 \mathscr{G} \mathrm{M} \right)^{4 i \mathscr{G} \mathrm{M} \omega}.
\end{equation}
Analytic continuation from the interior region across the horizon introduces a branch cut, implemented as
\[
r - 2 \mathscr{G} \mathrm{M} \;\to\; (2 \mathscr{G} \mathrm{M} - r) e^{i\pi},
\]
which yields a multiplicative factor for the outgoing mode such that
\[
\mathrm{A}_{\text{out}} = e^{-4\pi \mathscr{G} \mathrm{M} \omega} \, \mathrm{A}_{\text{in}}.
\]
Consequently, the associated relative transmission probability is
\begin{equation}\label{SchwGamma}
\Gamma \sim e^{-8\pi \mathscr{G} \mathrm{M} \omega} = e^{-\omega/T_{H}},\qquad T_{H}=\frac{1}{8\pi\mathscr{G}\mathrm{M}},
\end{equation}
which is the Boltzmann factor at the Hawking temperature. Had the continuation been performed at fixed Schwarzschild time, using the spatial factor \((r-2\mathscr{G}\mathrm{M})^{2i\mathscr{G}\mathrm{M}\omega}\) alone, one would obtain \(e^{-4\pi\mathscr{G}\mathrm{M}\omega}\), i.e.\ twice the Hawking temperature; this is the factor-of-two problem of quasi-classical tunnelling calculations, identified in Ref.~\cite{AkhmedovAkhmedovaSingleton2006} and resolved by the temporal contribution, the imaginary change of the time coordinate across the horizon \cite{Akhmedova2008,AkhmedovPillingSingleton2008}; see Ref.~\cite{Vanzo2011} for a review. Following \cite{DamourRuffini1976,Sannan1988}, normalising the probabilities of emission and absorption then yields the Bose--Einstein (or, for fermions, Fermi--Dirac) occupation number \(\bar{n}(\omega)=\bigl(e^{\omega/T_{H}}\mp1\bigr)^{-1}\).

From a classical standpoint, an asymptotic observer cannot detect particles emerging from within the event horizon. In contrast, the quantum-mechanical analysis demonstrates that the horizon does not act as a perfectly opaque barrier: analytic continuation across the branch cut produces a nonvanishing amplitude that couples modes localized in the interior region to those in the exterior. This reproduces the thermal spectrum of Hawking radiation \cite{Hawking1975} and agrees with the tunnelling/complex-path viewpoint \cite{ParikhWilczek2000,SrinivasanPadmanabhan1999,Vanzo2011}, which has been extended to fermions \cite{KernerMann2008}.

To demonstrate that the near-horizon physics is independent of the specific choice of \(\xi_{a}\), one may interpret Eq.~\eqref{SpecialTVF} as the representation of the translation vector fields in isotropic coordinates and subsequently apply the procedure outlined above. In the Schwarzschild case, this is implemented by setting \(h(r) = 0\), which leads to
\[
f(r) = \frac{(2r + \mathscr{G}\mathrm{M})^{3}}{4r^{2}\left(2r - \mathscr{G}\mathrm{M} \right)},
\]
\[
\mathrm{V}(r) = \frac{1}{2}\left[\left(\frac{2r - \mathscr{G}\mathrm{M}}{2r + \mathscr{G}\mathrm{M}} \right)^{2} - 1\right],
\]
and
\[
\varphi^{2} = \frac{1}{f^{2}}.
\]
It can then be verified explicitly that the transition probability remains invariant. Nevertheless, away from the horizon, the two resulting Hamiltonians are, in general, not isospectral and therefore correspond to distinct physical descriptions.

The requirements of Sec.~\ref{sec:applications} select between these two frames. By (R2) the Killing time fixes \(\phi^2=-\tilde g_{00}\), so both are orthonormal frames of the same spatial metric \(g\), the optical metric of the Schwarzschild spacetime. That metric is not flat, but in the isotropic coordinates used above, whose radius we denote here by \(\bar r\), it is conformally flat,
\begin{equation}
g_{ij}\,dx^i dx^j=f^2\,\delta_{ij}\,dx^i dx^j ,
\end{equation}
with \(f\) the function given above for \(h=0\) and a factor that is regular on the whole exterior, \(\bar r>\tfrac12\mathscr{G}\mathrm{M}\). By (R3) the spatial translation fields are therefore conformally Cartesian, \(\xi_{(i)}=f^{-1}\partial_i\), which is the frame with \(h=0\). Its flows are complete, because \(f^{-1}\) vanishes linearly at \(\bar r=\tfrac12\mathscr{G}\mathrm{M}\) and the horizon lies at infinite flow parameter; its radial combination \(n^i\xi_{(i)}=f^{-1}\partial_{\bar r}\) is the tortoise derivative \(\partial_{r_*}\). Condition~\eqref{eq:hermiticity} holds with \(\varphi^2=f^{-2}\), and the structure functions have no totally antisymmetric part.

In terms of the Schwarzschild radius \(r\) and \(\phi=(1-2\mathscr{G}\mathrm{M}/r)^{1/2}\), the isotropic radius is \(\bar r=r(1+\phi)^2/4\), so that in closed form
\begin{equation}\label{eq:h0closed}
f=\frac{4}{\phi\,(1+\phi)^2},\qquad \varphi=\frac{\phi\,(1+\phi)^2}{4},
\end{equation}
and, with \(\chi=\bar r\,\Psi\), the effective potential of~\eqref{eq:radialEq} becomes
\begin{equation}\label{eq:Veffh0}
\mathrm{V}_{\rm eff}(r)=-\frac{\mathscr{G}\mathrm{M}}{r}+\frac{\mathscr{G}\mathrm{M}\,\phi\,(1+3\phi)}{2r^3(1+\phi)} .
\end{equation}
This exceeds~\eqref{eq:VeffTwisted} by \(\mathscr{G}\mathrm{M}\,\phi\,(1-\phi)(1+2\phi)/[2r^3(1+\phi)]\), which vanishes at the horizon, so \(\mathrm{V}_{\rm eff}\to-\tfrac12\) there and Eqs.~\eqref{eq:branchpoint}--\eqref{SchwGamma} are unchanged. In the notation of Sec.~\ref{sec:stationary}, the frame with \(h=0\) has \(u=\varphi/\phi=(1+\phi)^{2}/4\) and
\begin{equation}\label{eq:USchw}
\mathrm{U}=\frac{2\mathscr{G}^{2}\mathrm{M}^{2}\,(1+2\phi)}{r^{4}\,\phi\,(1+\phi)^{2}}\simeq\frac{3\mathscr{G}^{2}\mathrm{M}^{2}}{2r^{4}}\quad(r\to\infty),
\end{equation}
while the frame with \(f=1\) has \(u=1\) and \(\mathrm{U}=0\). For a neutron at the surface of the Earth, \(\hbar^{2}\mathrm{U}/2m\) is about \(4\times10^{-55}\,\mathrm{eV}\), some 40 orders of magnitude below the energy scale of Ref.~\cite{Jenke2014}.

The frame with \(f=1\) has the same metric but is twisted. For the family~\eqref{SpecialTVF}, with \(r\) the radial coordinate used there, the totally antisymmetric part of the structure functions is
\begin{equation}\label{eq:axial}
\mathcal{A}(r)=\frac{2\left[\,r f h f'-r f^2h'-2h\left(f^2+h^2\right)\right]}{3r\left(f^2+h^2\right)^2},
\end{equation}
which vanishes only when \(\sin\chi=C/r^2\), where \(\chi=\arctan(h/f)\) is the twist angle and \(C\) is a constant. The frame with \(f=1\) has \(\sin\chi=\sqrt{2\mathscr{G}\mathrm{M}/r}\), so it is not conformally Cartesian in any coordinates and is excluded. Within the family~\eqref{SpecialTVF} it is instead the only frame, up to the sign of \(h\), whose weight equals the conformal factor, \(\varphi=\phi\); with this weight the measure \(\sqrt{g}\,\varphi^2d^3x\) fixed by~\eqref{eq:hermiticity} is the Klein--Gordon measure \(\phi^{-1}\sqrt{\det\tilde g_{ij}}\,d^3x\). That requirement has no counterpart in minisuperspace, where \(\phi^2=6ka-2\Lambda a^3\) is the potential, negative for \(k=0\), \(\Lambda>0\) and zero for \(k=\Lambda=0\). Both frames give~\eqref{SchwGamma}, but only the frame with \(h=0\) should be used away from the horizon. The associated ADM energy~\cite{ADM2008} will be discussed elsewhere.

\subsection{Quantum mechanics on a rotating spacetime}\label{sec:kerr}
We consider a test particle whose worldline can be identified with a geodesic in Kerr spacetime \cite{Kerr1963}. In this setting, the spacetime metric constructed from the one-forms dual to the translational vector fields takes the form
\begin{equation}
    ds^{2}
    = -dt^{2} - 2\mathrm{B}_{\varphi}\,d\varphi\,dt
      + \widehat{g}_{ij}\,dx^{i}\,dx^{j}
      - \mathrm{B}_{\varphi}^{2}\,d\varphi^{2},
\end{equation}
where
\begin{equation}
    \mathrm{B}_{\varphi}
    = \frac{2\,\mathscr{G}\mathrm{M}r}{\rho^{2}-2\mathscr{G}\mathrm{M}r}\,a\sin^{2}\theta,
\end{equation}
and
\begin{equation}
    \widehat{g}_{ij}\,dx^{i}\,dx^{j}
    = \frac{\rho^{4}}{\rho^{2}-2\mathscr{G}\mathrm{M}r}
      \left(
        \frac{1}{\Delta}\,dr^{2}
        + d\theta^{2}
        + \frac{\Delta}{\rho^{2}-2\mathscr{G}\mathrm{M}r}\,\sin^{2}\theta\,d\varphi^{2}
      \right),
\end{equation}
with
\[
\rho^{2} = r^{2} + a^{2}\cos^{2}\theta,
\qquad
\Delta = r^{2} + a^{2} - 2\mathscr{G}\mathrm{M}r.
\]

Introducing oblate spheroidal coordinates \((r,\theta,\tilde{\varphi})\) via
\begin{equation}
    \begin{aligned}
        x^{1} &= \sqrt{r^{2}+a^{2}}\;\sin\theta\cos\tilde{\varphi},\\[4pt]
        x^{2} &= \sqrt{r^{2}+a^{2}}\;\sin\theta\sin\tilde{\varphi},\\[4pt]
        x^{3} &= r\cos\theta,
    \end{aligned}
\end{equation}
the radial coordinate \(r\) is defined implicitly through
\begin{equation}
    \frac{x_{1}^{2}+x_{2}^{2}}{r^{2}+a^{2}}
    + \frac{x_{3}^{2}}{r^{2}}
    = 1,
\end{equation}
while the azimuthal coordinates are related through their differentials,
\[
d\varphi
= d\tilde{\varphi}
  + \frac{a}{r^{2}+a^{2}}\,\frac{2\mathscr{G}\mathrm{M}r}{\Delta}\,dr
= d\tilde{\varphi}+\Big(\frac{a}{\Delta}-\frac{a}{r^{2}+a^{2}}\Big)\,dr,
\]
that is, upon integration,
\begin{equation}\label{eq:azimuths}
\varphi=\tilde{\varphi}+\frac{a}{r_{+}-r_{-}}\,\ln\frac{r-r_{+}}{r-r_{-}}-\arctan\frac{r}{a}+\text{const.},\qquad
r_{\pm}=\mathscr{G}\mathrm{M}\pm\sqrt{\mathscr{G}^{2}\mathrm{M}^{2}-a^{2}},
\end{equation}
where \(r_{\pm}\) are the roots of \(\Delta\). To first order in \(a\), \(\varphi-\tilde{\varphi}=a\,[\,1/r+\ln(1-2\mathscr{G}\mathrm{M}/r)/(2\mathscr{G}\mathrm{M})\,]+\text{const.}\)

Defining the scalar function
\[
\phi^{2} = 1 - \frac{2\mathscr{G}\mathrm{M}r}{\rho^{2}},
\]
the spacetime metric given above is conformally related to the Kerr metric, with \(\phi^{2}\) serving as the conformal factor. The corresponding gravitational potentials in this representation are
\(\phi^{2}\), \(\vec{\mathrm{B}}\), and \(\vec{\xi}^{(i)}\), where the spatial metric satisfies
\[
\widehat{g}_{ij} = \xi^{(k)}{}_{i}\,\xi_{(k)j},
\]
and its determinant is
\[
\sqrt{\widehat{g}}
= \bigl(\phi^{-2}\bigr)^{2}\,\rho^{2}\sin\theta.
\]
Beyond first order in \(a\) the requirements of Sec.~\ref{sec:applications} do not give the translation fields in closed form, for two reasons. First, (R2) normalises \(\partial_t\), whose norm \(\phi^2\) vanishes on the ergosurface \(\rho^2=2\mathscr{G}\mathrm{M}r\), which lies outside the horizon except at the poles. The Kerr spacetime has no Killing field that is timelike everywhere outside the horizon, so near the horizon (R2) would need an additional gauge condition. Second, \(\widehat{g}_{ij}\) is conformally flat to first order in \(a\) but not beyond, since its Cotton tensor is of order \(a^2\); (R3) would then require solving~\eqref{eq:hermiticity} together with a constant axial part of the structure functions. Instead, we consider the linearized regime obtained by expanding in the rotation parameter \(a\). In this limit one has
\begin{equation}
    \rho^{2} = r^{2} + \mathcal{O}(a^{2}), 
    \qquad 
    \Delta = r^{2}\phi^{2} + \mathcal{O}(a^{2}),
\end{equation}
and the metric \(\widehat{g}_{ij}\) coincides with the metric obtained in the case where the particle's worldline can be identified with a geodesic in Schwarzschild spacetime. We introduce the basis
\begin{equation}\label{eq:kerrBasis}
    \begin{aligned}
        n^{i} &= \frac{r}{\rho\sqrt{r^{2} + a^{2}}}\left(x^{i} + \frac{a^{2}x_{3}}{r^{2}}\delta^{i}_{3}\right),\\
        e^{i}{}_{\theta} &= n^{i}n_{3} - \delta^{i}_{3},\\
        e^{i}{}_{\varphi} &= \epsilon^{i}{}_{3j} n^{j}.
    \end{aligned}
\end{equation}
The one-form dual to the vector field generating time translations is
\begin{equation}
    \mathrm{B}_{\varphi} = \frac{2\mathscr{G}\mathrm{M}a}{r\phi^{2}}\sin^{2}\theta + \mathcal{O}(a^{2}),
\end{equation}
while the vector fields generating spatial translations have components
\begin{equation}\label{eq:kerrFields}
    \xi_{(i)}{}^{r}=\phi^2n_i+\mathcal{O}(a^2),\qquad
    \xi_{(i)}{}^{\theta}=\frac{\phi}{r\sin\theta}\,e_{i\theta}+\mathcal{O}(a^2),\qquad
    \xi_{(i)}{}^{\varphi}=\frac{\phi}{r\sin^2\theta}\,e_{i\varphi}+\mathcal{O}(a^2),
\end{equation}
where, to this order, the basis~\eqref{eq:kerrBasis} is evaluated at the Boyer--Lindquist azimuth \(\varphi\). Since \(\widehat{g}_{ij}\) has no term linear in \(a\), these are the fields with \(h=0\) of Sec.~\ref{sec:spherical}, without correction, now in closed form: \(\xi_{(i)}=f^{-1}\partial/\partial X^i\) with \(X^i=\bar r\,n^i\) and \(\bar r=r(1+\phi)^2/4\). They satisfy~\eqref{eq:hermiticity} with the weight~\eqref{eq:h0closed}, and the rotation enters only through \(\mathrm{B}_\varphi\). Evaluating the basis at \(\tilde\varphi\) instead would rotate the frame about the axis by the \(r\)-dependent angle \(\varphi-\tilde\varphi=\mathcal{O}(a)\) of~\eqref{eq:azimuths}, which violates~\eqref{eq:hermiticity}.
Moreover, the covariant derivatives take the form
\[
\mathfrak{D}_{r} = \partial_{r},\quad 
\mathfrak{D}_{\theta} = \partial_{\theta},\quad 
\mathfrak{D}_{\varphi} = \partial_{\varphi} + i e\,\frac{2\mathscr{G}\mathrm{M}a}{r\phi^{2}}\sin^{2}\theta.
\]
Because~\eqref{eq:hermiticity} holds, the Hamiltonian depends on the spatial frame only through the weight in~\eqref{eq:hermiticity}, which at this order depends only on \(r\) and therefore enters only the radial part of~\eqref{SchroEqOnStationarySpaces}. With \(\chi=\bar r\,\Psi\) its contribution is the second term of~\eqref{eq:Veffh0}, which vanishes at the horizon, while the angular terms and the coefficient \(\widehat{g}^{\varphi\varphi}\mathrm{B}_\varphi=2\mathscr{G}\mathrm{M}a/r^3\) of the cross term do not depend on the frame. Consequently, in the near-horizon region, equation \eqref{SchroEqOnStationarySpaces} reduces to
\begin{equation}
    \mathrm{E}_{\mathrm{N}} \chi 
    = -\frac{1}{2}\partial_{r_{*}}^{2}\chi 
      - i e \frac{a}{4\mathscr{G}^{2}\mathrm{M}^{2}}\,\partial_{\varphi}\chi 
      - \frac{1}{2}\chi.
\end{equation}
Exploiting axisymmetry, we decompose \(\chi\) as
\[
\chi(r,\varphi) = \mathrm{R}(r) e^{i m \varphi}.
\]
This reduces the above equation to
\begin{equation}
    \partial_{r_{*}}^{2}\mathrm{R} 
    = \left[\frac{e\,a\,m}{2\mathscr{G}^{2}\mathrm{M}^{2}} - (1 + 2\mathrm{E}_{\mathrm{N}})\right]\mathrm{R}.
\end{equation}
When
\begin{equation}
    i\partial_{\tau}\Psi = -\frac{1}{2}\Big\{\big(\xi_{(0)}{}^{\mu}\partial_{\mu}\big)^{2}\Psi + \Psi\Big\},
\end{equation}
one has \(e = \sqrt{2\mathrm{E}_{\mathrm{N}} + 1} \equiv \omega\), and the radial equation becomes \(\partial_{r_{*}}^{2}\mathrm{R} = -\bigl(\omega^{2}-2m\omega\Omega_{H}\bigr)\mathrm{R} = -(\omega-m\Omega_{H})^{2}\mathrm{R}+\mathcal{O}(a^{2})\), with \(\Omega_{H}\) defined below. Performing the analytic continuation at fixed advanced time, exactly as in the Schwarzschild case, the transmission probability is found to be
\begin{equation}\label{eq:KerrGamma}
    \Gamma \sim \exp\!\big[-8\pi\mathscr{G}\mathrm{M}\,(\omega - \Omega_{H} m)\big] = \exp\!\left[-\frac{\omega-m\Omega_{H}}{T_{H}}\right],
\end{equation}
where \(\Omega_{H} = \frac{a}{4\mathscr{G}^{2}\mathrm{M}^{2}} + \mathcal{O}(a^{2})\) is the angular velocity of the horizon and \(T_{H}=1/(8\pi\mathscr{G}\mathrm{M})+\mathcal{O}(a^{2})\). This reproduces, to linear order in \(a\), the superradiant shift \(\omega\to\omega-m\Omega_{H}\) of the thermal spectrum of a rotating black hole \cite{Hawking1975,DamourRuffini1976}, in agreement with tunnelling calculations in the Kerr and Kerr--Newman geometries \cite{JiangWuCai2006,KernerMann2008b}. For \(\omega<m\Omega_{H}\) the factor~\eqref{eq:KerrGamma} exceeds unity; this is the superradiant regime, in which Unruh found spontaneous emission \cite{Unruh1974}.

\subsection{Minisuperspace quantization and emergent time}\label{sec:cosmology}
We first quantize a minisuperspace model \cite{Misner1969} directly (i.e., without passing to an effective Lagrangian) and show that the Wheeler--DeWitt equation follows with an operator ordering fixed by the choice of translation field \cite{Wheeler1967,Kiefer2012}; its solutions must still be selected by boundary conditions, such as the no-boundary \cite{HartleHawking1983} and tunnelling \cite{Vilenkin1988} proposals. We then revisit the same model using an effective Lagrangian, in close analogy with the relativistic point particle, and show how a Schr\"odinger-type evolution can be recovered once an internal time variable is chosen \cite{Kiefer2012,Kuchar2011,Isham1993}. Finally, we turn to anisotropic minisuperspaces, in which the requirements of Sec.~\ref{sec:applications} fix the translation fields completely.
\subsubsection{Minisuperspace models}\label{sec:minisuperspace}

We consider the case in which the gravitational dynamics are governed by the Friedmann equations. These equations can be obtained from the action
\begin{equation}\label{FLRWLagrangian}
    \mathrm{S} = \int dt \Bigg\{ \frac{1}{2\frac{d\tau}{dt}}\,g(a)\left(\frac{d a}{dt} \right)^{2}-\frac{1}{2}\frac{d\tau}{dt}\,\phi^{2}(a)\Bigg\},
\end{equation}
where \(g(a)= 6a\) and \(\phi^{2}(a)=6k\,a-2\Lambda\,a^{3}\).\footnote{Up to a positive constant, \eqref{FLRWLagrangian} is minus the Einstein--Hilbert action reduced to closed FLRW geometries, so that the kinetic term of the scale factor is positive rather than carrying the familiar conformal-factor sign. The overall sign of the action has no effect on the classical equations or on the constraint \(\mathrm{H}=0\), but it fixes the direction of the internal-time evolution in Sec.~\ref{sec:internaltime}.} Since the configuration-space metric is not the Euclidean metric in Cartesian coordinates, i.e. \(g(a)\neq 1\), the pair \((a,\dot{a})\) does not coincide with the Cartesian-like coordinates \((\mathrm{X}(a),\frac{\mathrm{D}X}{dt})\) on the manifold on which the Lagrangian is defined. However, as the configuration space is one-dimensional and therefore flat, we can introduce a coordinate \(X(a)\) such that
\begin{equation}\label{eq:Xcosmic}
    \begin{aligned}
    \frac{\mathrm{D}X}{d\tau} &= \xi(a)\dot{a}= \sqrt{6a}\,\dot{a},\\[4pt]
    \xi(a) &= \partial_{a}\mathrm{X},
    \end{aligned}
\end{equation}
from which it follows that
\[
\mathrm{X}(a) = \frac{1}{9}(6a)^{3/2} = \frac{2\sqrt{6}}{3}\,a^{3/2}.
\]
In terms of this variable, the Lagrangian takes the form
\begin{equation}
    \mathscr{L} = \frac{1}{2\frac{d\tau}{dt}}\left(\frac{\mathrm{D}X}{dt}\right)^{2}-\frac{1}{2}\frac{d\tau}{dt}\,\phi^{2}\big(\mathrm{X}(a)\big).
\end{equation}
The corresponding Euler--Lagrange equations are
\begin{equation}
    \xi(a)\frac{d}{d\tau}\left(\frac{\mathrm{D}X}{d\tau} \right)-\frac{1}{2}\partial_{a}\phi^{2}=0,
\end{equation}
and there exists a conserved quantity,
\begin{equation}
    \frac{\partial\mathscr{L}}{\partial\frac{d\tau}{dt}}=-\mathrm{H},
\end{equation}
which generates evolution with respect to the parameter \(\tau\). The classical Friedmann equations are recovered by imposing the Hamiltonian constraint \(\mathrm{H}=0\).

We now quantize this minisuperspace model following the procedure outlined in the preceding sections. The variable \(\mathrm{X}(a)\) is Cartesian in the cosmic-time gauge \(d\tau/dt=1\), but it ranges over the half-line \(0<\mathrm{X}<\infty\), and the flow of its translation field \(\partial_{\mathrm{X}}=(6a)^{-1/2}\partial_{a}\) reaches \(a=0\) at a finite value of the flow parameter. The operator \(-i\partial_{\mathrm{X}}\) is therefore symmetric on \(L^{2}((0,\infty),d\mathrm{X})\) but not self-adjoint, and it has no self-adjoint extension, its deficiency indices being \((1,0)\) \cite{ReedSimon1975,Bonneau2001}; this field violates requirement (R1) of Sec.~\ref{sec:applications}. More generally, each of the fields \(\xi_{s}=(6a^{1+s})^{-1/2}\partial_{a}\) is Cartesian in the lapse gauge \(\vartheta^{2}=a^{s}\), and its flow reaches \(a=0\) at finite parameter for \(s>-3\) and \(a=\infty\) for \(s<-3\). (R1) therefore selects \(s=-3\), that is, \(\xi\propto a\,\partial_{a}\), which is Cartesian in the gauge \(\vartheta^{2}=\mathrm{X}^{-2}\) of Eq.~\eqref{eq:lapseRescaling}, where the configuration-space metric becomes \(dw^{2}\) with
\begin{equation}
    w=\ln\mathrm{X}(a)\in\mathbb{R}.
\end{equation}
This is also the field that FLRW inherits by (R4) from the anisotropic models of which it is a truncation, where it is fixed by normalising the symmetry generators (Sec.~\ref{sec:anisotropic}). In the \(a\)-representation the canonical operators are
\begin{equation}\label{eq:pihatFLRW}
    \widehat{\pi}=-i\,\partial_{w}=-\frac{2i}{3}\,a\,\partial_{a}\quad\text{and}\quad \widehat{w}=\ln\mathrm{X}(a),
\end{equation}
and one verifies straightforwardly that the canonical commutation relation
\begin{equation}
    [\widehat{\pi},\widehat{w}]=-i
\end{equation}
is satisfied. The inner product with respect to which \(\widehat{\pi}\) is symmetric is
\begin{equation}\label{eq:IPFLRW}
    \langle\Psi|\Psi\rangle=\int_{-\infty}^{\infty}dw\,|\Psi|^{2}=\frac{3}{2}\int_{0}^{\infty}\frac{da}{a}\,|\Psi(a)|^{2},
\end{equation}
and on this space \(\widehat{\pi}\) is self-adjoint, since \(w\) ranges over the whole real line. In this gauge the Hamiltonian operator is \(\widehat{\mathrm{H}}=-\tfrac12\partial_{w}^{2}+\tfrac12\mathrm{X}^{2}\phi^{2}\), and the Hamiltonian constraint becomes the minisuperspace Wheeler--DeWitt equation
\begin{equation}\label{WdW}
    \bigl(a\,\partial_{a}\bigr)^{2}\Psi(a)=6a^{3}\phi^{2}(a)\,\Psi(a).
\end{equation}
(The sign of the potential term follows from \(\mathrm{H}=\frac{1}{2}\pi^{2}+\frac{1}{2}\phi^{2}\), the Legendre transform of \eqref{FLRWLagrangian}, which reproduces the Friedmann equation \(\dot{a}^{2}+k-\Lambda a^{2}/3=0\) upon imposing \(\mathrm{H}=0\).) Because the translation field is a vector field on configuration space, it is unchanged by the rescaling of the lapse, \((g,\phi^{2},d\tau)\to(\vartheta^{2}g,\vartheta^{-2}\phi^{2},\vartheta^{2}d\tau)\): the measure and the momentum operator are unchanged, the Hamiltonian constraint is multiplied by \(\vartheta^{-2}\), and the Wheeler--DeWitt equation and its solutions are the same in every gauge. A translation field that is Killing in one gauge is conformal Killing in another, and its charge is the same and conserved on the constraint surface. The kinetic operator in \eqref{WdW} is the Laplace--Beltrami operator of the configuration-space metric in the gauge in which the translation field is Cartesian, so the ordering is fixed by the choice of translation field. In the cosmic-time gauge \eqref{WdW} reads \(-\tfrac12(\partial_{\mathrm{X}}^{2}+\mathrm{X}^{-1}\partial_{\mathrm{X}})\Psi+\tfrac12\phi^{2}\Psi=0\). After the similarity transformation \(\Psi\to\mathrm{X}^{1/2}\Psi\), which maps the measure \(d\mathrm{X}/\mathrm{X}\) to \(d\mathrm{X}\), it differs from the Laplace--Beltrami ordering of the metric \(g(a)\,da^{2}\), \(-\tfrac12\partial_{\mathrm{X}}^{2}\Psi+\tfrac12\phi^{2}\Psi=0\), by the potential \(-\hbar^{2}/(8\mathrm{X}^{2})=-3\hbar^{2}/(64a^{3})\).

In one dimension each field \(\xi_{s}\) gives the Laplace--Beltrami operator of its own gauge, \(\vartheta^{2}\Delta_{\vartheta^{2}g}=(6a)^{-1}a^{-q}\partial_{a}\bigl(a^{q}\partial_{a}\bigr)\) with \(\vartheta^{2}=a^{s}\) and \(q=-(1+s)/2\). This is the family of orderings parametrized by Hawking and Page \cite{HawkingPage1986}, whose exponent is our \(q\). The Laplace--Beltrami ordering of the cosmic-time gauge, \(s=0\), has \(q=-1/2\). The ordering selected here, \(s=-3\), has \(q=1\) and is the one Hawking and Page adopted, the Laplacian of the natural metric on the two-dimensional minisuperspace of the scale factor and a scalar field; its sector independent of the scalar field is Eq.~\eqref{WdW} (Sec.~\ref{sec:anisotropic}). Because the two-dimensional Laplacian is conformally covariant, that ordering does not depend on the lapse. Halliwell fixed the ordering by requiring invariance under redefinitions of both the minisuperspace coordinates and the lapse \cite{Halliwell1988}. This gives the conformally covariant operator \(\Delta_{G}-\xi_{d}\,\mathcal{R}[G]\), with \(\xi_{d}=(d-2)/[4(d-1)]\), on a \(d\)-dimensional minisuperspace with metric \(G\), which for \(d=2\) is the ordering of Hawking and Page. For \(d=1\) no such operator exists, since \(\mathcal{R}[G]=0\) and a change of lapse alters the first-derivative term of \(\Delta_{G}\). The requirement of Ref.~\cite{Halliwell1988} therefore does not fix the ordering of the one-dimensional model, and here it is fixed by (R1); Sec.~\ref{sec:anisotropic} compares the two prescriptions in higher dimensions.
\subsubsection{Introducing time evolution}\label{sec:internaltime}

Analogously to the case of a relativistic point particle, the Lagrangian \eqref{FLRWLagrangian} is invariant under the rescaling
\begin{equation}\label{eq:lapseRescaling}
    g(a)\to \tilde{g}(a)=\vartheta^{2}g(a),\quad\phi^{2}\to\tilde{\phi}^{2}=\vartheta^{-2}\phi^{2}, \quad d\tau\to d\tilde{\tau}=\vartheta^{2}d\tau.
\end{equation}
We may exploit this gauge freedom to introduce a new time parameter \(\alpha\) (not to be confused with the coupling constant of Sec.~\ref{sec:lagrangian}), defined through
\[
d\alpha = a\,d\tau,
\]
such that, after an overall rescaling of the action by the constant factor \(1/6\) (which may be absorbed into the normalisation of the action), the Lagrangian can be rewritten in the form
\begin{equation}
    \mathscr{L} = \frac{a^{2}}{2\,\frac{d\alpha}{dt}}\left( \frac{da}{dt} \right)^{2}
    - \frac{d\alpha}{dt}\left( \frac{k}{2} - \frac{\Lambda}{6} a^{2} \right).
\end{equation}
In this parametrization it becomes manifest that the Euler--Lagrange equations for the scale factor \(a\) are independent of the spatial curvature parameter \(k\). Consequently, one can introduce an effective Lagrangian
\begin{equation}
    \mathscr{L}_{\text{eff}} = \frac{a^{2}}{2\,\frac{d\alpha}{dt}}\left( \frac{da}{dt} \right)^{2}
    + \frac{d\alpha}{dt}\,\frac{\Lambda}{6} a^{2},
\end{equation}
in direct analogy with the effective description of relativistic point particles discussed in the previous sections. Since the omitted term \(-\frac{d\alpha}{dt}\frac{k}{2}\) is linear in the lapse, the full Hamiltonian constraint becomes \(\mathrm{H}_{\text{eff}}=-k/2\): the spatial curvature is promoted from a fixed parameter to a conserved quantity conjugate to the internal time \(\alpha\). This is the minisuperspace analogue of unimodular gravity, in which the cosmological constant plays the same role \cite{Unruh1989,HenneauxTeitelboim1989}, and is closely related to the use of matter clocks such as dust to deparametrise the theory \cite{BrownKuchar1995}. The relation can be made precise. The curvature term of the Friedmann equation scales like a perfect fluid with \(w=-1/3\), and \(\alpha\) corresponds to the lapse \(N=1/a=a^{3w}\), for which the Hamiltonian of such a fluid in Schutz's formalism is linear in the fluid momentum. The internal time \(\alpha\) is therefore the fluid time of a \(w=-1/3\) fluid, with \(k\) playing the role of its conserved energy \cite{Alvarenga2002}, and it belongs to the same family of fluid clocks as unimodular time, which is the case \(w=-1\).

From this expression one immediately obtains
\[
\frac{\mathrm{DX}}{dt} = a\frac{da}{dt},
\qquad
\mathrm{X}(a) = \frac{1}{2}a^{2}.
\]

Rewriting the Lagrangian in this way leaves the classical dynamics, i.e., the equations of motion, unchanged. Nevertheless, it alters the phase-space functions that generate evolution with respect to the variable \(a\).

In strict correspondence with the relativistic point-particle case, we now assume that the Hamiltonian associated with \(\mathscr{L}_{\text{eff}}\) is a conserved quantity,
\[
\mathrm{H} = -\frac{\partial\mathscr{L}_{\text{eff}}}{\partial\left(\frac{d\alpha}{dt}\right)}
           = \frac{1}{2}\,\pi^{2} - \frac{\Lambda a^{2}}{6},
\]
and is not subject to a Hamiltonian constraint forcing it to vanish identically.

The variable \(\mathrm{X}=a^{2}/2\) is Cartesian in this gauge but again ranges over a half-line, and its translation field \(a^{-1}\partial_{a}\) is not complete. We therefore keep the translation field of Sec.~\ref{sec:minisuperspace}; only the lapse gauge has changed. In the representation where the scale factor \(a\) serves as the configuration variable, the momentum operator is again
\begin{equation}\label{eq:pihatInternal}
    \widehat{\pi} = -i\,\partial_{w}=-\frac{2i}{3}\,a\,\partial_{a},
\end{equation}
with \(w=\tfrac32\ln a+\text{const.}\) as in Sec.~\ref{sec:minisuperspace}, symmetric with respect to the measure \(dw\propto da/a\) on \(0<a<\infty\). The kinetic term of the above Hamiltonian is quantized, as in \eqref{eq:staticSchrodinger}, as the Laplace--Beltrami operator of the configuration-space metric \(a^{2}da^{2}\) of this gauge, weighted by that measure. Canonical quantization then yields the Schr\"odinger equation
\begin{equation}\label{eq:internalTime}
    i\,\partial_{\alpha}\Psi(a)
    = -\frac{1}{2}\,a\,\partial_{a}\Bigl(\frac{1}{a^{3}}\,\partial_{a}\Psi(a)\Bigr) - \frac{\Lambda a^{2}}{6}\,\Psi(a),
\end{equation}
which governs the evolution of the wave function \(\Psi(a)\) with respect to the time variable \(\alpha\). In terms of \(\mathrm{X}=a^{2}/2\), the unitary map \(\Psi\to(2\mathrm{X})^{-1/2}\Psi\) from \(L^{2}(da/a)\) to \(L^{2}(d\mathrm{X})\) takes the operator on the right-hand side to
\begin{equation}\label{eq:internalTimeX}
    -\frac{1}{2}\,\partial_{\mathrm{X}}^{2}+\frac{3\hbar^{2}}{8\mathrm{X}^{2}}-\frac{\Lambda}{3}\,\mathrm{X}.
\end{equation}
The inverse-square term has exactly the strength at which the operator becomes essentially self-adjoint at \(\mathrm{X}=0\), and at large \(\mathrm{X}\) the linear potential is in the limit-point case as well \cite{ReedSimon1975}. Evolution in \(\alpha\) is therefore unitary without a boundary condition at \(a=0\), such as the condition that \(\Psi\) vanish there proposed by DeWitt \cite{Wheeler1967}. The incomplete field \(a^{-1}\partial_{a}\) would instead give \(-\tfrac12\partial_{\mathrm{X}}^{2}-\tfrac{\Lambda}{3}\mathrm{X}\) on the half-line, which has a one-parameter family of self-adjoint extensions; unitarity would then require a boundary condition at \(a=0\), a further input of the kind discussed in Sec.~\ref{sec:stationary}.

The operator~\eqref{eq:internalTimeX} is known from affine quantization. With the dilation generator \(\mathrm{D}=\tfrac12(\mathrm{X}\mathrm{P}+\mathrm{P}\mathrm{X})\), \(\mathrm{P}=-i\hbar\,\partial_{\mathrm{X}}\), one has \(\mathrm{D}\,\mathrm{X}^{-2}\mathrm{D}=\mathrm{P}^{2}+3\hbar^{2}/(4\mathrm{X}^{2})\), so~\eqref{eq:internalTimeX} equals \(\tfrac12\mathrm{D}\,\mathrm{X}^{-2}\mathrm{D}-\tfrac{\Lambda}{3}\mathrm{X}\). This is Klauder's affine quantization of \(\tfrac12p^{2}\) \cite{Klauder2012}, and the inverse-square term is the repulsive potential it produces, which has been used to remove the cosmological singularity \cite{FanuelZonetti2013,Bergeron2014}. Here the dilation generator is not postulated: it is the momentum along the complete field \(a\,\partial_{a}\) selected by (R1), as in Isham's canonical-group quantization on the half-line \cite{Isham1984}. For \(\Lambda>0\) and \(k\le0\) the classical solutions reach \(a=0\) at a finite value of \(\alpha\), so \(\alpha\) is a slow clock in the sense of Gotay and Demaret \cite{GotayDemaret1983}. Because the evolution is unitary, wave packets that follow such a solution are reflected at \(\mathrm{X}=0\), and the classical singularity is replaced by a bounce. In the fluid-time quantization of Refs.~\cite{GielenMenendezPidal2020,GielenMenendezPidal2022} the same reflection follows from a boundary condition imposed for unitarity; here no such condition is needed. That unitarity and the fate of the classical singularity depend on the choice of clock is a general feature of quantum cosmology \cite{GotayDemaret1983,GielenMenendezPidal2020,GielenMenendezPidal2022}.

This illustrates, in a simple cosmological setting, the contrast between the ``timeless'' Wheeler--DeWitt quantization (arising from the Hamiltonian constraint \(\mathrm{H}=0\)) and a Schr\"odinger-type dynamics obtained after trading the reparametrization freedom for an explicit choice of internal time. It provides a concrete realisation of one of the standard responses to the problem of time in canonical quantum gravity \cite{Kuchar2011,Isham1993}; for relational alternatives see \cite{PageWootters1983,Rovelli2004}.

\subsubsection{Anisotropic minisuperspace and non-commuting momenta}\label{sec:anisotropic}

In one dimension every translation field is Cartesian in some lapse gauge, and there is no symmetry for (R2) to normalise; in Sec.~\ref{sec:minisuperspace} the choice was made by (R1) within the Hawking--Page family. Higher-dimensional minisuperspaces have symmetries, and the requirements of Sec.~\ref{sec:applications} then fix the translation fields. By (R4) they also fix the FLRW case.

\paragraph{Bianchi I.}
For the Bianchi I metric with Misner anisotropies \(\beta_\pm\),
\begin{equation}\label{eq:BImetric}
ds^2=-N^2dt^2+a^2\Big[e^{2(\beta_++\sqrt3\beta_-)}dx^2+e^{2(\beta_+-\sqrt3\beta_-)}dy^2+e^{-4\beta_+}dz^2\Big],
\end{equation}
the action normalized as in~\eqref{FLRWLagrangian} is
\begin{equation}\label{eq:BIaction}
\mathrm{S}=\int dt\left\{\frac{1}{2\frac{d\tau}{dt}}\left[6a\Big(\frac{da}{dt}\Big)^2-6a^3\Big(\frac{d\beta_+}{dt}\Big)^2-6a^3\Big(\frac{d\beta_-}{dt}\Big)^2\right]-\frac12\,\frac{d\tau}{dt}\,\phi^2(a)\right\},
\qquad \phi^2=-2\Lambda a^3,
\end{equation}
which reduces to~\eqref{FLRWLagrangian} with \(k=0\) at \(\beta_\pm=0\). With \(u\equiv\mathrm{X}(a)=\tfrac{2\sqrt6}{3}a^{3/2}\), the Cartesian variable of~\eqref{eq:Xcosmic}, and \(\psi_\pm=\tfrac32\beta_\pm\), the configuration-space metric in cosmic-time gauge is
\begin{equation}\label{eq:BIG}
G=du^2-u^2\big(d\psi_+^2+d\psi_-^2\big),\qquad \mathcal{R}[G]=-\frac{2}{u^2}.
\end{equation}
The shifts \(\beta_\pm\to\beta_\pm+\mathrm{const.}\) are symmetries of~\eqref{eq:BIaction} without fixed points. Their generators \(\partial_{\psi_\pm}\) have norm \(u\) in cosmic-time gauge, so (R2) selects \(\vartheta^2=u^{-2}\), Misner's gauge \cite{Misner1969}, with lapse proportional to \(a^3\), in which configuration space is flat and complete,
\begin{equation}\label{eq:BIMisner}
\tilde G=dw^2-d\psi_+^2-d\psi_-^2,\qquad w=\ln u\in\mathbb{R}.
\end{equation}
By (R3) the translation fields are \(\partial_w\) and \(\partial_{\psi_\pm}\). They commute, their flows are complete, and the measure is \(dw\,d\psi_+\,d\psi_-\). Writing the conserved anisotropy charges as \(K_\pm\), with \(K=(K_+^2+K_-^2)^{1/2}\), the Wheeler--DeWitt equation and its solutions are
\begin{gather}
\left[-\tfrac12\,\partial_w^2+\tfrac12\big(\partial_{\psi_+}^2+\partial_{\psi_-}^2\big)+\tfrac12\,u^2\phi^2\right]\Psi=0,
\label{eq:BIWDW}\\
\Psi=e^{i(K_+\psi_++K_-\psi_-)}\,Z_{iK/2}\!\left(2\sqrt{\Lambda/3}\;a^3\right),
\label{eq:BIsol}
\end{gather}
where \(Z\) is any Bessel function. Classically, \((\dot a/a)^2=\Lambda/3+K^2/(16a^6)\), with the shear term falling as \(a^{-6}\).

The cosmic-gauge frame, \(\xi_{(0)}=\partial_u=(6a)^{-1/2}\partial_a\) and \(\xi_{(\pm)}=u^{-1}\partial_{\psi_\pm}\), also satisfies~\eqref{eq:hermiticity}, with \(\varphi^2=u^{-2}\), but it violates (R1) and (R2). The flow of \(\partial_u\) stops at \(u=0\), so \(-i\partial_u\) has no self-adjoint extension, and the frame is anholonomic, \([\xi_{(0)},\xi_{(\pm)}]=-u^{-1}\xi_{(\pm)}\). The difference is observable in principle: the Wheeler--DeWitt equation of the cosmic-gauge frame is equivalent to~\eqref{eq:BIWDW} with \(K^{2}\) replaced by \(K^{2}-\hbar^{2}/4\), which changes the Bessel order in~\eqref{eq:BIsol} from \(iK/2\) to \(\tfrac i2\sqrt{K^2-\hbar^2/4}\). Near \(a=0\) the relation between the momentum conjugate to \(w\) and the anisotropy charge then becomes \(p_w^2=K^2-\hbar^2/4\), whereas the frame selected by the requirements preserves the classical Kasner relation \(p_w^2=K^2\). The selected frame reproduces the ordering of Halliwell \cite{Halliwell1988}: with \(d=3\) and \(\mathcal{R}[G]\) as in~\eqref{eq:BIG}, the conformally covariant operator \(\Delta_G-\tfrac18\mathcal{R}[G]\) of the cosmic-time gauge is equivalent to~\eqref{eq:BIWDW} with \(K^2\) unchanged, while the cosmic-gauge frame gives the plain Laplace--Beltrami ordering, which that requirement excludes.

\paragraph{FLRW and a massless scalar field.}
By (R4) the FLRW translation field is the isotropic restriction \(\xi=\partial_w=\tfrac23\,a\,\partial_a\) used in Secs.~\ref{sec:minisuperspace} and \ref{sec:internaltime}, and the sector \(K=0\) of~\eqref{eq:BIsol} solves~\eqref{WdW} with \(k=0\). A massless scalar field \(\sigma\) is handled in the same way. Its shift symmetry has no fixed points, and normalising it gives the flat, complete gauge \(dw^2-d\psi^2\), with \(\psi=(3\pi\mathscr{G})^{1/2}\sigma\), commuting momenta, and a zero-momentum sector that reproduces~\eqref{WdW}, as (R4) requires.

\paragraph{Where non-commutativity remains.}
Non-commuting translation momenta survive the requirements when the gauge fixed by (R2) is not flat. The simplest cosmological example adds to FLRW a homogeneous \(SU(2)\)-valued field \(U(t)\): an \(O(4)\) sigma model with Lagrangian density \(-\tfrac{F^2}{4}\,\mathrm{tr}\big(\partial_\mu U^\dagger\partial^\mu U\big)\). In the normalization of~\eqref{FLRWLagrangian} the configuration-space metric is \(G=6a\,da^2-8\pi\mathscr{G}F^2a^3\,d\Omega_3^2\). The left and right actions of \(SU(2)\) on \(U\) are symmetries without fixed points, with norm proportional to \(u\) in cosmic-time gauge, so (R2) again selects \(\vartheta^2=u^{-2}\):
\begin{equation}\label{eq:S3metric}
\tilde G=dw^2-R^2\,d\Omega_3^2,\qquad R^2=3\pi\mathscr{G}F^2.
\end{equation}
This space is conformally flat only locally: no factor regular on all of \(\mathbb{R}\times S^3\) maps it to a flat metric, because a flat, simply connected Lorentzian space contains no compact spacelike hypersurface. It is, however, the group manifold of \(\mathbb{R}\times SU(2)\), which acts simply transitively by isometries. By (R3) the translation fields are \(\xi_{(0)}=\partial_w\) and \(\xi_{(i)}=R^{-1}e_i\), with \(e_i\) an oriented triad of left-invariant fields on the unit sphere \(S^3\cong SU(2)\):
\begin{equation}\label{eq:S3algebra}
[\xi_{(i)},\xi_{(j)}]=\frac{2}{R}\,\epsilon_{ij}{}^{k}\,\xi_{(k)},\qquad
[\xi_{(0)},\xi_{(i)}]=0,\qquad
\{\pi_{(i)},\pi_{(j)}\}=-\frac{2}{R}\,\epsilon_{ij}{}^{k}\,\pi_{(k)}.
\end{equation}
This is the minisuperspace counterpart of~\eqref{eq:su2bracket}, with \(\alpha=2/R\). The operators \(\widehat\pi_{(i)}=-i\xi_{(i)}\) are self-adjoint on \(S^3\), and their Casimir \(\sum_i\widehat\pi_{(i)}^2\) has eigenvalues \(n(n+2)\hbar^2/R^2\), \(n=0,1,2,\dots\), with degeneracy \((n+1)^2\). The Wheeler--DeWitt equation separates as
\begin{equation}\label{eq:S3sol}
\Psi=\mathcal{Y}_n(U)\,Z_{i\nu_n}\!\left(2\sqrt{\Lambda/3}\;a^3\right),\qquad \nu_n=\frac{\sqrt{n(n+2)}}{2R},
\end{equation}
where \(\mathcal{Y}_n\) is a harmonic of degree \(n\) on \(S^3\). Classically \((\dot a/a)^2=\Lambda/3+\mathcal{C}/(16a^6)\), with \(\mathcal{C}\) the conserved Casimir. In the quantum theory this stiff-matter term is quantized, \(\mathcal{C}=n(n+2)\hbar^2/R^2\), just as the momentum and energy of the particle on \(S^3\) are quantized in Secs.~\ref{sec:group} and \ref{sec:spherical}. The sector \(n=0\) reproduces~\eqref{WdW} with \(k=0\), as (R4) requires. Here (R4) and the conformally covariant ordering of Ref.~\cite{Halliwell1988} differ. With \(d=4\) and \(\mathcal{R}[\tilde G]=-6/R^2\), the term \(-\tfrac16\mathcal{R}[\tilde G]=1/R^2\) adds \(\hbar^2/R^2\) to the Casimir, giving \(\mathcal{C}=(n+1)^2\hbar^2/R^2\), and the sector \(n=0\) would then not reduce to~\eqref{WdW}. The quantized stiff-matter term therefore distinguishes the two orderings.

For the general, non-diagonal Bianchi I model the shape space is \(SL(3,\mathbb{R})/SO(3)\), which admits no complete flat gauge either. There (R3) selects the left-invariant fields of the triangular (Iwasawa) group acting on triads \(h=bb^{\mathrm T}\), and the momenta close on a solvable Lie algebra; we leave this case for future work, for which the quantization of the non-diagonal model with conditional symmetries \cite{Christodoulakis2002} is the natural benchmark.

\section{Limitations and outlook}\label{sec:limitations}
The results presented here are subject to several limitations that we make explicit. (i) The quantization procedure has been formulated only for time-independent (static or stationary) backgrounds, where a timelike Killing field singles out the evolution parameter. (ii) In spacetimes without a timelike Killing field, and in minisuperspaces without symmetries, requirement (R2) of Sec.~\ref{sec:applications} does not fix the gauge, and the translation fields require an additional gauge condition; the same holds near the horizon of the Kerr spacetime beyond linear order in the rotation parameter, where \(\partial_{t}\) is not timelike. Independence of the tunnelling amplitude from the choice of \(\xi_{a}\) has been demonstrated only in the monopole sector \(l=0\). (iii) Once the translation fields are fixed, the prescription determines the terms of order \(\hbar^{2}\) in the Hamiltonian, but other prescriptions differ from it by such terms (Sec.~\ref{sec:stationary}); only observation can decide between them. For the cases considered here the differences, about \(10^{-45}\,\mathrm{eV}\) for a neutron in terrestrial matter and \(4\times10^{-55}\,\mathrm{eV}\) at the surface of the Earth, lie 31 to 40 orders of magnitude below the \(10^{-14}\,\mathrm{eV}\) scale of neutron gravity-resonance spectroscopy \cite{Jenke2014}. (iv) The Kerr analysis is carried out to linear order in the rotation parameter, where the translation fields take the closed form~\eqref{eq:kerrFields}; beyond that order the spatial metric \(\widehat{g}_{ij}\) is not conformally flat. (v) The cosmological applications are restricted to minisuperspaces with symmetries and to the models obtained from them by truncation. Extending the analysis beyond these restrictions is left for future work.

\section{Conclusion}\label{sec:conclusion}
We have reformulated the dynamics of a relativistic particle in terms of generalized variables \(\mathrm{X}^{a}(x)\) and translation one-forms \(\xi^{a}{}_{\mu}\). The resulting equations of motion, Hamel's equations for the quasi-velocities \(\mathrm{DX}^{a}/d\tau\), are covariant term by term, and the induced Poisson structure is the canonical one written in the momenta \(\pi_{a}\) along the translation fields. Covariance of the classical theory does not depend on this reformulation; its role is to single out the momenta that are quantized.

In the resulting quantum theory the momenta are represented by \(-i\xi_{a}\), and requiring these operators to be symmetric fixes the inner product. In static and stationary spacetimes the Schr\"odinger equation differs from the minimally coupled Klein--Gordon equation by a single potential of order \(\hbar^{2}\), fixed by the translation fields \cite{DeWitt1957,Podolsky1928}. The construction does not remove the ordering ambiguity of curved-space quantum mechanics; it ties it to the choice of translation fields, which we fix by four requirements---completeness, a gauge fixed by symmetry, Cartesian form where the geometry allows, and inheritance under truncation---that apply to test particles and minisuperspaces alike. Applied to near-horizon black-hole physics, the formalism yields thermal tunnelling amplitudes at the Hawking temperature \cite{Hawking1975,DamourRuffini1976,ParikhWilczek2000,Vanzo2011}, including the superradiant shift \(\omega\to\omega-m\Omega_{H}\) in the slowly rotating Kerr case, for which the requirements give the translation fields in closed form. In FLRW cosmology the requirements select a complete translation field, for which the momentum operator is self-adjoint and the Wheeler--DeWitt equation acquires the ordering of Hawking and Page \cite{HawkingPage1986,Kiefer2012}. Internal-time evolution, closely related to unimodular gravity \cite{Unruh1989,HenneauxTeitelboim1989}, is then generated by the affine quantization of the kinetic term \cite{Klauder2012} and is unitary without the boundary condition at \(a=0\) proposed by DeWitt \cite{Wheeler1967}. In anisotropic minisuperspaces they fix the quantization completely, and when the configuration space admits no flat gauge the momenta close on a non-Abelian algebra whose structure constants are set by the geometry. In Bianchi~I the result coincides with Halliwell's conformally covariant ordering \cite{Halliwell1988}; in the \(SU(2)\) model it does not, and the spectrum of the quantized stiff-matter term distinguishes the two.

These results provide a concrete bridge from coordinate-covariant classical dynamics to quantum mechanics in gravitational fields. They identify where the remaining freedom of the quantum theory resides---in the translation fields and the terms of order \(\hbar^{2}\) they determine---and thereby what an observation would have to measure to decide between prescriptions.

\begin{acknowledgments}
One of the authors (LH) acknowledges financial support in the form of a doctoral fellowship awarded by Stellenbosch University, South Africa. We thank the referee for comments that led to substantial improvements of the manuscript.

The authors used an AI language-model assistant for editorial assistance with language and
\LaTeX\ formatting; all scientific content, derivations, and conclusions are the authors' own,
and the authors take full responsibility for the manuscript.

\end{acknowledgments}

\end{document}